\documentclass[11pt,letterpaper]{article}
\usepackage[margin=1in]{geometry}
\usepackage[T1]{fontenc}
\usepackage{lmodern}
\usepackage{microtype}
\usepackage{amsmath,amssymb}
\usepackage{graphicx}
\usepackage[font=small,labelfont=bf]{caption}
\usepackage[section]{placeins}
\usepackage[numbers,sort&compress]{natbib}
\usepackage[hidelinks]{hyperref}

\title{Adaptive Anisotropic Gaussian Reparameterization for Ground-Penetrating Radar Full-Waveform Inversion}
\author{Yuxin Liu, Pu Yang, Deshan Feng, Zhengyang Fang, Xun Wang, and Bin Zhang\\[0.4em]
\small School of Geosciences and Info-Physics, Central South University, Changsha 410083, China\\
\small \texttt{yx\_liu@csu.edu.cn}}
\date{}
\hypersetup{
    pdftitle={Adaptive Anisotropic Gaussian Reparameterization for Ground-Penetrating Radar Full-Waveform Inversion},
    pdfauthor={Yuxin Liu, Pu Yang, Deshan Feng, Zhengyang Fang, Xun Wang, and Bin Zhang}
}

\begin{document}
\maketitle
\begin{abstract}
Full-waveform inversion (FWI) of ground-penetrating radar (GPR) data can estimate high-resolution subsurface relative permittivity, yet restricted surface aperture, single-offset recording, and uncertain starting models frequently cause cycle skipping or short-wavelength artifacts.  Combining an implicit neural representation with multiresolution feature grids helps recover finer detail, but the grid nodes remain fixed during inversion. In this work, we propose Gaussian-Reparameterized FWI, which represents perturbations to the starting permittivity model as a sum of anisotropic Gaussian basis functions. The inversion updates the amplitude of each Gaussian and also changes its center, principal-axis scales, and orientation. This allows the basis functions to adapt to subsurface interfaces during waveform fitting. Gradient-guided densification adds smaller Gaussians in regions of high accumulated gradient energy. We use the analytic Jacobian to examine how each group of parameters shapes local permittivity updates. In the Overthrust ablation, learning the basis geometry lowers reconstruction error relative to a fixed Gaussian basis with the same number of trainable parameters, and densification lowers it further under the tested schedule. In synthetic benchmarks, the proposed method performs comparably to the neural-grid hybrid under enclosing acquisition and achieves the lowest permittivity root mean square error among the tested methods under both surface multioffset and surface common-offset acquisition. At Yuelu Mountain, our method recovers consistent shallow interfaces near the fault from 11 uniform starting models with relative permittivities from 5 to 15, indicating that imaging these interfaces was not sensitive to the background permittivity.

\smallskip
\noindent\textbf{Keywords:} Anisotropic Gaussians, full-waveform inversion, ground-penetrating radar, model reparameterization.
\end{abstract}

\section{Introduction}

Resolving shallow subsurface interfaces and material contrasts is important for characterizing near-surface geology, including fault zones and layered deposits. Ground-penetrating radar (GPR) records electromagnetic waveforms whose arrival times, phases, and amplitudes contain high-resolution information about subsurface electrical properties \cite{brandt2009radar, feng2023efficient}. Full-waveform inversion (FWI) uses this information to estimate quantitative property distributions by matching recorded data with waveforms predicted by an electromagnetic model \cite{LavoueEtAl2014, feng2020frequency}. FWI is a strongly nonlinear inverse problem, and this nonlinearity is particularly difficult to handle in surface common-offset GPR surveys, where the limited aperture and fixed source-receiver separation restrict subsurface illumination and leave some structures poorly constrained. When the initial model is inaccurate, or the recorded data contain little usable low-frequency energy, least-squares waveform matching is particularly prone to cycle skipping. The inversion may then align the wrong cycles of the predicted and observed waveforms and converge to a spurious local minimum \cite{SunEtAl2025GPR, luo2023low}.

Conventional FWI addresses these difficulties by changing different parts of the inversion. Wavefield reconstruction inversion expands the search space to include the wavefield as an independent variable, and it relaxes the wave equation constraint during optimization \cite{VanLeeuwenHerrmann2013}. Envelope and optimal-transport methods instead modify the objective to make waveform comparisons less sensitive to phase mismatch \cite{ChiEtAl2014, YangEtAl2018}. Another way to reduce the risk of cycle skipping is to recover the large-scale background before attempting to resolve finer structure. Data-domain multiscale inversion follows this principle in the data domain by fitting the low-frequency part of the observed waveforms before introducing higher frequencies \cite{BunksEtAl1995}. Its effectiveness depends on having usable low-frequency data. A coarse-to-fine progression can also be imposed directly in the model domain. A coarse B-spline basis restricts early updates to smooth, large-scale variations, and knot refinement later admits shorter wavelengths \cite{BarnierEtAl2023}. With a prescribed refinement schedule, however, the locations where finer degrees of freedom are introduced are fixed in advance rather than selected as the inversion proceeds.

Deep learning offers a different way to use radar waveforms for subsurface imaging. Supervised methods such as GPRNet learn a direct mapping from radar records to electromagnetic velocity \cite{LeongZhu2021}. Dai et al. \cite{dai2022dmrf} used a two-stage network to suppress clutter from heterogeneous soil and reconstruct the permittivity of buried objects from GPR B-scans. They can make predictions without running an iterative inversion for each survey, but the mapping is learned from survey and subsurface examples that may differ from those encountered in the field. A network can also assist selected steps of an iterative inversion without learning the full inverse mapping. In a multiscale GPR FWI workflow, Liu et al. \cite{LiuEtAl2024Multifrequency} used a convolutional network to predict low-frequency data from higher-frequency records and a super-resolution network to transfer models between computational grids. The subsurface model was still estimated by fitting waveforms. The governing equation can also constrain the network directly. In seismic inversion, physics-informed neural networks approximate the wavefield by fitting the recorded data and penalizing residuals of the wave equation \cite{RashtBeheshtEtAl2022, SongAlkhalifah2022}. In radar inversion, a residual of Maxwell's equations has similarly been used to constrain estimates of depth-dependent permittivity \cite{AzizAlipour2026}.

A neural network can also represent the unknown subsurface model rather than the wavefield. In a scalar-wave FWI study, Herrmann et al. \cite{HerrmannEtAl2023} separated the choice of material representation from that of the forward solver and found that a neural material representation reduced oscillatory artifacts while retaining a numerical wave solver. The model representation can also influence which spatial scales the inversion recovers first \cite{ZhuEtAl2022, WuMa2025}. Many neural networks learn slowly varying components of a target function before finer variations, a tendency known as the frequency principle or spectral bias \cite{XuEtAl2020, RahamanEtAl2019}. When the network represents a spatial property field, this tendency can favor lower model wavenumbers early in the inversion. The resulting coarse-to-fine progression resembles data-domain frequency continuation, but frequency continuation explicitly changes the temporal frequency bands used to fit the waveforms. This connection motivated implicit FWI (IFWI), first developed for seismic imaging and later applied to GPR \cite{SunEtAl2023Seismic, SunEtAl2025GPR}. IFWI uses a coordinate network to represent a continuous property field, and it estimates the network weights for each survey by minimizing waveform misfit without pretraining or paired training examples. The preference for smooth updates can help recover the large-scale background from an inaccurate starting model, but it can also slow the recovery of short-wavelength detail.

Several variants of IFWI seek a better balance between stable background recovery and the recovery of finer structure \cite{yang2025gabor, chen2025full, zhang2026enhancing}. Multigrid parametric encoding learns features on a prescribed hierarchy of grids and can accelerate short-wavelength recovery, but seismic tests show that it can be sensitive to inaccurate starting models \cite{ChenEtAl2026}. The INR-grid hybrid (IG-FWI) combines multigrid features with an implicit neural representation (INR) to improve robustness, although its performance still depends on the grid resolutions and the frequency settings of the coordinate network \cite{ChenEtAl2026}. Fourier-reparameterized IFWI learns combinations of predefined Fourier bases in the network weights, reducing sensitivity to the activation frequency \cite{KangEtAl2026}. These variants change the model representation to control how readily the inversion recovers different spatial scales. Making shorter wavelengths easier to represent does not by itself determine where fine-scale corrections should occur or how far they should extend. Localized basis functions make the location and extent of each correction explicit. In electromagnetic inverse scattering, Winters et al. \cite{winters2009sparsity} estimated dielectric contrast by fitting the coefficients of a prescribed set of Gaussian basis functions while keeping their geometry fixed. Allowing the centers, scales, and orientations to vary would let the inversion adapt where each correction acts and how it is distributed around that location. How does this geometric freedom change the model updates in GPR FWI, and can it improve the recovery of fine-scale permittivity structure under limited illumination?

To investigate this question, we introduce Gaussian-Reparameterized FWI for GPR. Inspired by Gaussian splatting \cite{KerblEtAl2023, lu2024scaffold, yu2024mip, lee2024compact}, we represent the perturbation to an initial relative-permittivity model as a sum of anisotropic Gaussian functions. The model is fitted by comparing observed waveforms with those predicted by an electromagnetic solver. Because the Gaussian basis functions can move and change shape during inversion, this representation provides a direct way to investigate how basis geometry affects local model updates.

The main contributions of this study are summarized as follows:

(1) We develop an explicit reparameterization that separates learning the geometry of existing basis functions from adding local degrees of freedom. The waveform misfit drives updates to Gaussian amplitudes, centers, scales, and orientations. A separate gradient-guided densification step introduces finer-scale basis functions in selected regions.

(2) We use the analytic Jacobian of the Gaussian representation to examine how geometric degrees of freedom change the spatial pattern of model updates. For each comparison, we hold the background model and permittivity gradient fixed and compute first-order reference updates for different groups of Gaussian parameters. We also compare learnable geometry with a denser fixed basis at the same number of trainable parameters to test whether learning geometry improves recovery beyond what can be achieved by adding fixed basis functions.

(3) We evaluate Gaussian-Reparameterized FWI under idealized enclosing, surface multioffset, and surface common-offset acquisition. The method achieves a model error comparable to that of IG-FWI in the enclosing benchmark, and it yields the lowest model root mean square error (RMSE) among the methods compared in both surface benchmarks. We also test sensitivity to additive noise and to changes in the starting model. In the Yuelu Mountain field survey, the method recovered the same major shallow interfaces near the fault across 11 uniform starting models with relative permittivities ranging from 5 to 15. This consistency indicates that imaging these interfaces did not require a precise estimate of the background permittivity or prior knowledge of the layer boundaries.

\section{Methods}
\label{sec-methods}

\begin{figure}[htbp]
    \centering
    \includegraphics[width=\linewidth]{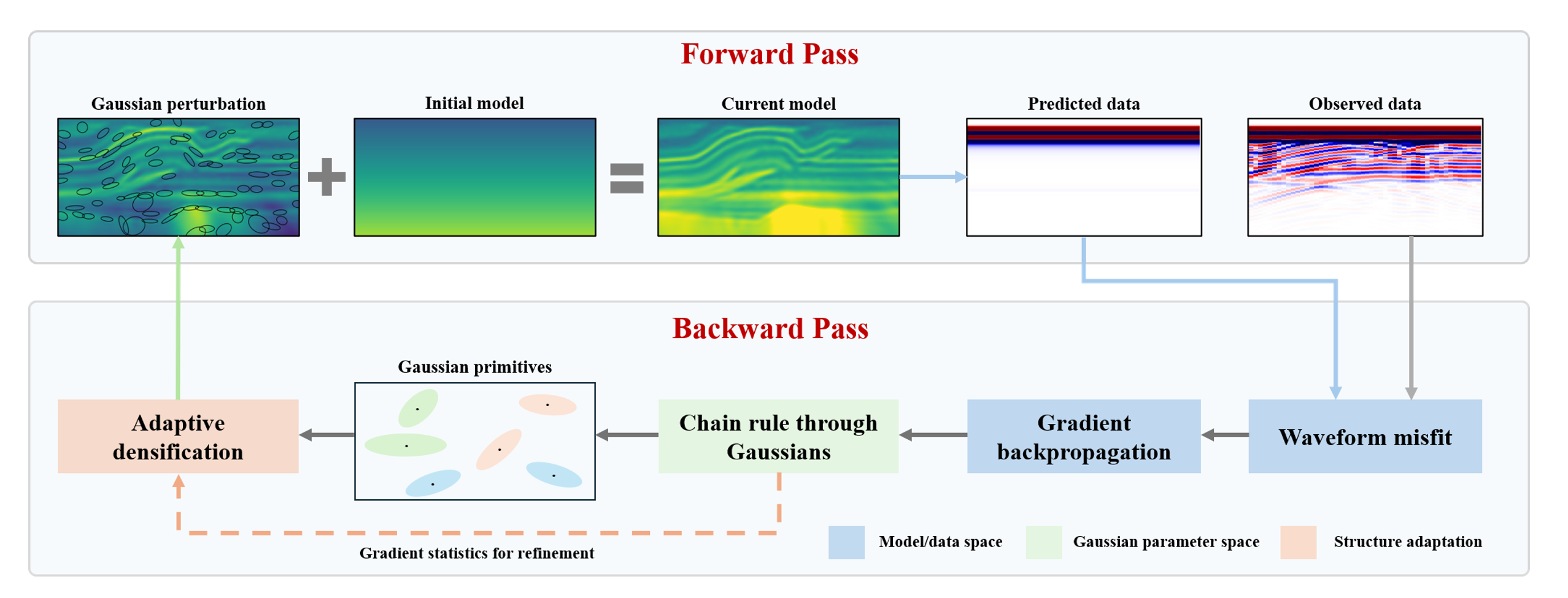}
    \caption{Workflow of Gaussian-Reparameterized FWI, illustrated with the additive perturbation mapping used in the synthetic experiments.}
    \label{fig-workflow}
\end{figure}

The proposed inversion workflow is illustrated in Fig.~\ref{fig-workflow}. In the forward pass, anisotropic Gaussian primitives generate a continuous permittivity perturbation that combines with the starting model to form the gridded relative-permittivity distribution for two-dimensional (2-D) electromagnetic simulation. In the backward pass, the waveform-misfit gradient is backpropagated through the representation at every iteration to update Gaussian amplitudes, centers, principal scales, and orientations via Adam, while accumulated model-space gradient statistics periodically trigger adaptive densification in under-resolved regions.

In the remainder of this section, we first formulate all compared parameterizations within a common electromagnetic FWI framework, then review the implicit and hybrid neural baselines, and finally detail the explicit anisotropic Gaussian representation, its gradient-guided densification rule, and the Jacobian-based update diagnostic.

\subsection{Electromagnetic Forward Modeling and Reparameterized FWI}
\label{sec-methods-forward}

We formulate all inversions under 2-D transverse-magnetic Maxwell wave propagation in the $(x, z)$ plane with invariance along $y$. Let $\mathbf{x} = (z, x)^\top$ denote a spatial location, where $z$ is depth and $x$ is the horizontal coordinate. The active electromagnetic field components are the out-of-plane electric field $E_y$ and the in-plane magnetic fields $(H_x, H_z)$, governed by
\begin{align}
    \mu_0 \frac{\partial H_x}{\partial t} &= -\frac{\partial E_y}{\partial z}, \qquad
    \mu_0 \frac{\partial H_z}{\partial t} = \frac{\partial E_y}{\partial x}, \nonumber \\
    \varepsilon_0 \varepsilon_r(\mathbf{x}) \frac{\partial E_y}{\partial t} + \sigma(\mathbf{x}) E_y &= \frac{\partial H_z}{\partial x} - \frac{\partial H_x}{\partial z} - J_y(\mathbf{x}, t),
    \label{eq-maxwell-tm}
\end{align}
where $\varepsilon_0$ and $\mu_0$ are the free-space permittivity and magnetic permeability, $\varepsilon_r(\mathbf{x})$ is the relative permittivity, $\sigma(\mathbf{x})$ is the electrical conductivity, and $J_y(\mathbf{x}, t)$ is the source current density. Throughout this study, magnetic permeability is fixed at $\mu_0$, electrical conductivity $\sigma(\mathbf{x})$ is held at prescribed background values ($0$ in air and fixed values in the subsurface), and only the relative permittivity $\varepsilon_r(\mathbf{x})$ is inverted. Equation~\eqref{eq-maxwell-tm} is solved in the time domain on a staggered finite-difference grid (fourth-order accurate in space and second-order leapfrog in time) surrounded by convolutional perfectly matched layers, with sources injected on $E_y$ and receiver waveforms sampled from $E_y$.

Rather than optimizing independent cell values directly, reparameterized FWI expresses the subsurface perturbation $r_\theta(\mathbf{x})$ through a trainable parameter vector $\theta \in \mathbb{R}^{N_p}$ (whereas conventional grid FWI directly stores cellwise permittivities in $\theta$). Evaluated on the $N_g = N_z N_x$ forward-modeling cells, the perturbation $r_\theta(\mathbf{x})$ is applied within the subsurface domain to update the prescribed starting model $m_0(\mathbf{x})$ (keeping $\varepsilon_r = 1$ in the air layer) and bounded within the admissible permittivity interval to produce the gridded permittivity vector $\mathbf{m}_\theta \in \mathbb{R}^{N_g}$. All reparameterizations are initialized such that $r_{\theta_0}(\mathbf{x}) = 0$ everywhere, ensuring that every inversion starts strictly from $m_0(\mathbf{x})$.

Given the electromagnetic forward modeling operator $\mathcal{F}$ and observed radar records $\mathbf{d}_{\mathrm{obs}}$, the waveform misfit objective and its gradient with respect to $\theta$ follow the chain rule:
\begin{equation}
    \mathcal{L}(\theta) = \operatorname{MSE}\!\bigl(\mathcal{F}(\mathbf{m}_\theta), \mathbf{d}_{\mathrm{obs}}\bigr),
    \label{eq-fwi-loss}
\end{equation}
\begin{equation}
    \nabla_\theta \mathcal{L} = B_\theta^\top \mathbf{g}_m, \qquad
    B_\theta = \frac{\partial \mathbf{m}_\theta}{\partial \theta}, \qquad
    \mathbf{g}_m = \nabla_{\mathbf{m}} \mathcal{L}.
    \label{eq-chain-rule}
\end{equation}
In Equation \eqref{eq-chain-rule}, the discrete electromagnetic adjoint-state calculation provides the cellwise permittivity gradient $\mathbf{g}_m \in \mathbb{R}^{N_g}$, while the representation Jacobian $B_\theta \in \mathbb{R}^{N_g \times N_p}$ governs how physical waveform sensitivity is projected onto and coupled across the trainable parameters $\theta$ via reverse-mode automatic differentiation. Equations~\eqref{eq-fwi-loss} and \eqref{eq-chain-rule} define the core optimization structure shared across all experiments; benchmark-specific data schedules, such as the stagewise filtering of the multifrequency grid baseline and the low-pass filtered shot mini-batching used in the field survey, are described in Section~\ref{sec-experiments}.

\subsection{Neural Model Representations: IFWI and IG-FWI}
\label{sec-methods-neural}

Before introducing the explicit Gaussian basis, we summarize two neural parameterizations that represent distinct strategies for spatial coupling. IFWI models the permittivity perturbation as a continuous function of spatial coordinates using a sinusoidal multilayer perceptron $f_\theta : \mathbb{R}^2 \to \mathbb{R}$ \cite{SunEtAl2023Seismic, SunEtAl2025GPR}. Evaluating the network at the grid coordinates $\mathbf{x}$ and subtracting its initial output $f_{\theta_0}(\mathbf{x})$ yields the anchored residual:
\begin{equation}
    r_\theta^{\mathrm{IFWI}}(\mathbf{x}) = f_\theta(\mathbf{x}) - f_{\theta_0}(\mathbf{x}),
    \label{eq-ifwi}
\end{equation}
which guarantees $r_{\theta_0}^{\mathrm{IFWI}}(\mathbf{x}) = 0$ at update $0$. Because every network weight influences the output across the entire domain, IFWI serves as a globally coupled baseline whose spectral bias naturally favors smooth, low-wavenumber updates early in the inversion.

To accelerate the recovery of fine-scale structure, IG-FWI extracts a global feature vector $\mathbf{v}_{\mathrm{INR}}(\mathbf{x})$ from a sinusoidal coordinate branch and a localized feature vector $\mathbf{v}_{\mathrm{MPE}}(\mathbf{x})$ from a multigrid parametric encoding (MPE) branch, decoding their concatenation through a shallow multilayer perceptron $h_\psi$ \cite{ChenEtAl2026}. Subtracting the initial output defines the anchored hybrid perturbation:
\begin{equation}
    \begin{aligned}
        r_\theta^{\mathrm{IG}}(\mathbf{x}) &=
            f_\theta^{\mathrm{IG}}(\mathbf{x}) - f_{\theta_0}^{\mathrm{IG}}(\mathbf{x}), \\
        f_\theta^{\mathrm{IG}}(\mathbf{x}) &=
            h_\psi\!\left(\frac{1}{\sqrt{2}}
                \bigl[\mathbf{v}_{\mathrm{MPE}}(\mathbf{x});\,
                \mathbf{v}_{\mathrm{INR}}(\mathbf{x})\bigr]\right).
    \end{aligned}
    \label{eq-igfwi}
\end{equation}
Rather than the hash-table encodings common in three-dimensional (3-D) graphics, our 2-D implementation employs 16 dense multiresolution feature grids with two learnable scalars per node, queried via bilinear interpolation over normalized coordinates. Because each grid node only affects cells within its local interpolation stencil, IG-FWI introduces localized degrees of freedom that sharpen interfaces faster than a pure coordinate network. However, its grid node locations, cell aspect ratios, and orientations remain fixed throughout optimization. In contrast, the Gaussian representation introduced next learns not only the amplitude of each localized basis function, but also where it is positioned, how far it extends, and along which direction it aligns.

\subsection{Explicit Anisotropic Gaussian Representation}
\label{sec-methods-gaussian}

We parameterize the subsurface perturbation using $K$ explicit 2-D anisotropic Gaussian basis functions evaluated at the forward-grid coordinates $\mathbf{x} = (z, x)^\top$ (expressed in grid-cell units). For the $i$-th Gaussian, let $\boldsymbol{\mu}_i = (\mu_{i,1}, \mu_{i,2})^\top$ denote its center and $\phi_i$ its orientation angle. The 2-D rotation matrix $R(\phi_i)$ transforms the spatial offset into local principal-axis coordinates $\mathbf{q}_i(\mathbf{x})$:
\begin{equation}
    \begin{aligned}
        R(\phi_i) &=
            \begin{bmatrix}
                \cos\phi_i & -\sin\phi_i \\
                \sin\phi_i &  \cos\phi_i
            \end{bmatrix}, \\
        \mathbf{q}_i(\mathbf{x}) &=
            (q_{i,1}, q_{i,2})^\top
            = R(\phi_i)^\top(\mathbf{x} - \boldsymbol{\mu}_i).
    \end{aligned}
    \label{eq-gaussian-local-coords}
\end{equation}
Let $s_{i,k} = \exp(\ell_{i,k})$ denote the standard deviation along principal axis $k \in \{1,2\}$, parameterized via the log-scale $\ell_{i,k}$ to ensure positivity. The unit-peak Gaussian basis function $G_i(\mathbf{x})$ and the resulting perturbation field $r_\theta(\mathbf{x})$ are given by
\begin{equation}
    \begin{aligned}
        G_i(\mathbf{x}) &=
            \exp\!\left[-\frac{1}{2}\sum_{k=1}^{2}
                \frac{q_{i,k}^2}{s_{i,k}^2}\right], \\
        r_\theta(\mathbf{x}) &= \sum_{i=1}^{K} a_i G_i(\mathbf{x}),
    \end{aligned}
    \label{eq-gaussian-sum}
\end{equation}
where $a_i \in \mathbb{R}$ is the signed amplitude. Each Gaussian is thus governed by six trainable scalars $\{a_i, \mu_{i,1}, \mu_{i,2}, \ell_{i,1}, \ell_{i,2}, \phi_i\}$, equivalent to a spatial covariance matrix $\Sigma_i = R(\phi_i)\operatorname{diag}(s_{i,1}^2, s_{i,2}^2)R(\phi_i)^\top$. Unlike 3-D Gaussian splatting \cite{KerblEtAl2023}, which relies on camera projection and alpha compositing, our formulation directly sums signed basis functions on the 2-D physical grid.

At the start of each inversion, we initialize a dyadic hierarchy of $L_0$ levels ($\ell = 0, \dots, L_0 - 1$) across the subsurface domain. Level $\ell$ places $2^\ell \times 2^{\ell+1}$ cell-centered Gaussians with vertical and horizontal spacings $h_{z,\ell}$ and $h_{x,\ell}$, isotropic initial standard deviations $s_{i,1} = s_{i,2} = \max(0.6 \max(h_{z,\ell}, h_{x,\ell}), s_{\min})$, zero orientation angle $\phi_i = 0$, and zero amplitude $a_i = 0$. Setting $a_i = 0$ ensures $r_{\theta_0}(\mathbf{x}) = 0$ everywhere, so the inversion starts strictly from $m_0(\mathbf{x})$.

To maintain well-conditioned basis geometry during optimization, each Adam step is followed by a projection of the geometric parameters. Centers $\boldsymbol{\mu}_i$ are clamped to the subsurface domain, and log-scales $\ell_{i,1}, \ell_{i,2}$ are clamped to $[\log s_{\min}, \log s_{\max}]$. In addition, whenever a Gaussian's vertical marginal standard deviation $\sqrt{\Sigma_{i,zz}}$ exceeds a threshold $s_{z,\max}$, we compress its covariance vertically via $\Sigma_i \leftarrow D \Sigma_i D$ with $D = \operatorname{diag}(s_{z,\max}/\sqrt{\Sigma_{i,zz}}, 1)$ and update $(\ell_{i,1}, \ell_{i,2}, \phi_i)$ from the resulting eigendecomposition. This vertical extent constraint prevents broad basis functions from rigidly coupling well-illuminated shallow layers to poorly constrained deep zones.

\subsection{Gradient-Guided Densification}
\label{sec-methods-densification}

Continuous Adam updates relocate, rescale, and rotate the existing Gaussian basis functions, but they cannot increase the local density of degrees of freedom where complex interfaces demand finer spatial resolution. To adaptively allocate finer basis functions where waveform residuals continue to drive strong model-space updates (Fig.~\ref{fig-workflow}), we accumulate the cellwise squared permittivity gradient across iterations $t$ between consecutive refinement checks and score each active Gaussian by integrating this energy over its unit-peak footprint:
\begin{equation}
    E(\mathbf{x}) = \sum_{t} g_{m,t}(\mathbf{x})^2, \qquad
    S_i = \sum_{\mathbf{x}} G_i(\mathbf{x}) E(\mathbf{x}).
    \label{eq-densification-score}
\end{equation}

At each check, an active Gaussian is eligible for refinement if it has not been split previously and half of its smaller principal standard deviation remains at least $s_{\min}$. Among the eligible candidates, we select the top fraction $\rho$ ranked by $S_i$ (rounded up to at least one, subject to the maximum basis capacity) and then reset $E(\mathbf{x})$ to zero. Each selected parent Gaussian is retained in the model and marked as refined, while four child Gaussians are spawned symmetrically along its two principal axes at distances of $\pm \tfrac{1}{2}s_{i,1}$ and $\pm \tfrac{1}{2}s_{i,2}$ from $\boldsymbol{\mu}_i$, with their centers clamped to the subsurface domain. The children inherit the parent's orientation $\phi_i$ and are initialized with half of its principal standard deviations ($\tfrac{1}{2}s_{i,1}, \tfrac{1}{2}s_{i,2}$) and zero amplitudes ($a_i = 0$). Because the child amplitudes start at zero, inserting the refined basis leaves the current permittivity field strictly unchanged while providing localized degrees of freedom for subsequent iterations.

\subsection{Jacobian-Based Diagnostic for First-Order Updates}
\label{sec-methods-jacobian}

The partial derivatives of an individual term $a_i G_i(\mathbf{x})$ with respect to its six parameters govern how different degrees of freedom reshape the permittivity perturbation. When the spatial offset is expressed in the local principal-axis coordinates $(q_{i,1}, q_{i,2})$ of Equation \eqref{eq-gaussian-local-coords}, differentiation with respect to $a_i$ simply recovers $G_i(\mathbf{x})$ and scales the existing footprint in place. Differentiating with respect to the center $\boldsymbol{\mu}_i$ introduces odd factors proportional to $q_{i,k}/s_{i,k}^2$, forming a dipole pattern of opposite-signed lobes across the center that shifts a local permittivity contrast. Differentiating with respect to the log-scales $\ell_{i,k}$ introduces even factors $q_{i,k}^2/s_{i,k}^2$ that widen or narrow the footprint along each principal axis, whereas differentiating with respect to the orientation $\phi_i$ introduces the cross term $q_{i,1}q_{i,2}(s_{i,2}^{-2} - s_{i,1}^{-2})$, producing a quadrupole pattern that rotates an anisotropic Gaussian and vanishes identically when $s_{i,1} = s_{i,2}$.

To isolate how these geometric mechanisms translate the physical waveform sensitivity into model updates, we follow \cite{ChenEtAl2026} and freeze the permittivity model together with its electromagnetic adjoint gradient $\mathbf{g}_m$ at a single inversion checkpoint. For any subset $\mathcal{S}$ of Gaussian parameters, we define the first-order reference update in model space as
\begin{equation}
    \mathbf{u}_{\mathcal{S}}
    = -B_{\mathcal{S}} D_{\mathcal{S}}
        B_{\mathcal{S}}^\top \mathbf{g}_m,
    \label{eq-reference-update}
\end{equation}
where $B_{\mathcal{S}}$ comprises the columns of the representation Jacobian $B_\theta$ corresponding to $\mathcal{S}$. Here, $B_{\mathcal{S}}^\top$ projects the cellwise adjoint gradient onto the selected parameter subset, the diagonal matrix $D_{\mathcal{S}}$ scales each parameter sensitivity by its frozen optimizer step factor, and $B_{\mathcal{S}}$ maps the resulting parameter perturbation back to the forward grid. Specifically, the diagonal entry for parameter $p \in \mathcal{S}$ is evaluated at the checkpoint as
\begin{equation}
    [D_{\mathcal{S}}]_{pp}
    = \frac{\eta_p \min(c_p/50, 1)}{\sqrt{\hat{v}_p} + \epsilon},
    \label{eq-diagnostic-weight}
\end{equation}
where $\eta_p$ is the base learning rate, $\min(c_p/50, 1)$ accounts for a 50-step linear learning-rate warmup indexed by the active update count $c_p$ of the parent or newly spawned Gaussian, $\hat{v}_p$ is the bias-corrected second-moment estimate from Adam, and $\epsilon$ is a numerical stabilizer.

Because $D_{\mathcal{S}}$ is diagonal and held fixed at the checkpoint, the reference updates of disjoint parameter subsets are linearly additive ($\mathbf{u}_{\mathcal{S}_1 \cup \mathcal{S}_2} = \mathbf{u}_{\mathcal{S}_1} + \mathbf{u}_{\mathcal{S}_2}$). Rather than reproducing a full Adam step with first-moment momentum and post-step clamping, Equation \eqref{eq-reference-update} provides a clean decomposition of the instantaneous spatial update patterns enabled by amplitudes, centers, scales, and orientations, which we analyze alongside the matched-budget ablation in Section~\ref{sec-discussion-geometry}. Accordingly, the diagnostic is used to compare update patterns rather than to predict final inversion accuracy or uniqueness.

\section{Experiments}
\label{sec-experiments}

In this section, we compare model recovery across three synthetic benchmarks. The double-cross model uses an idealized enclosing acquisition, and the Overthrust model is tested with both surface multioffset and surface common-offset acquisition. We conclude with a field application, where the true permittivity is unknown, and the comparison is based on waveform fit and recovered structure.

\subsection{Double-Cross Benchmark with Enclosing Acquisition}

The double-cross benchmark compares model parameterizations under an idealized enclosing acquisition. By placing sources and receivers on all four sides of the targets, we reduce the aperture and offset restrictions of surface acquisition. This configuration provides a reference for assessing how the different parameterizations recover the shapes and contrasts of the anomalies when illumination is not restricted to the surface.

\begin{figure}[htbp]
    \centering
    \includegraphics[width=\linewidth]{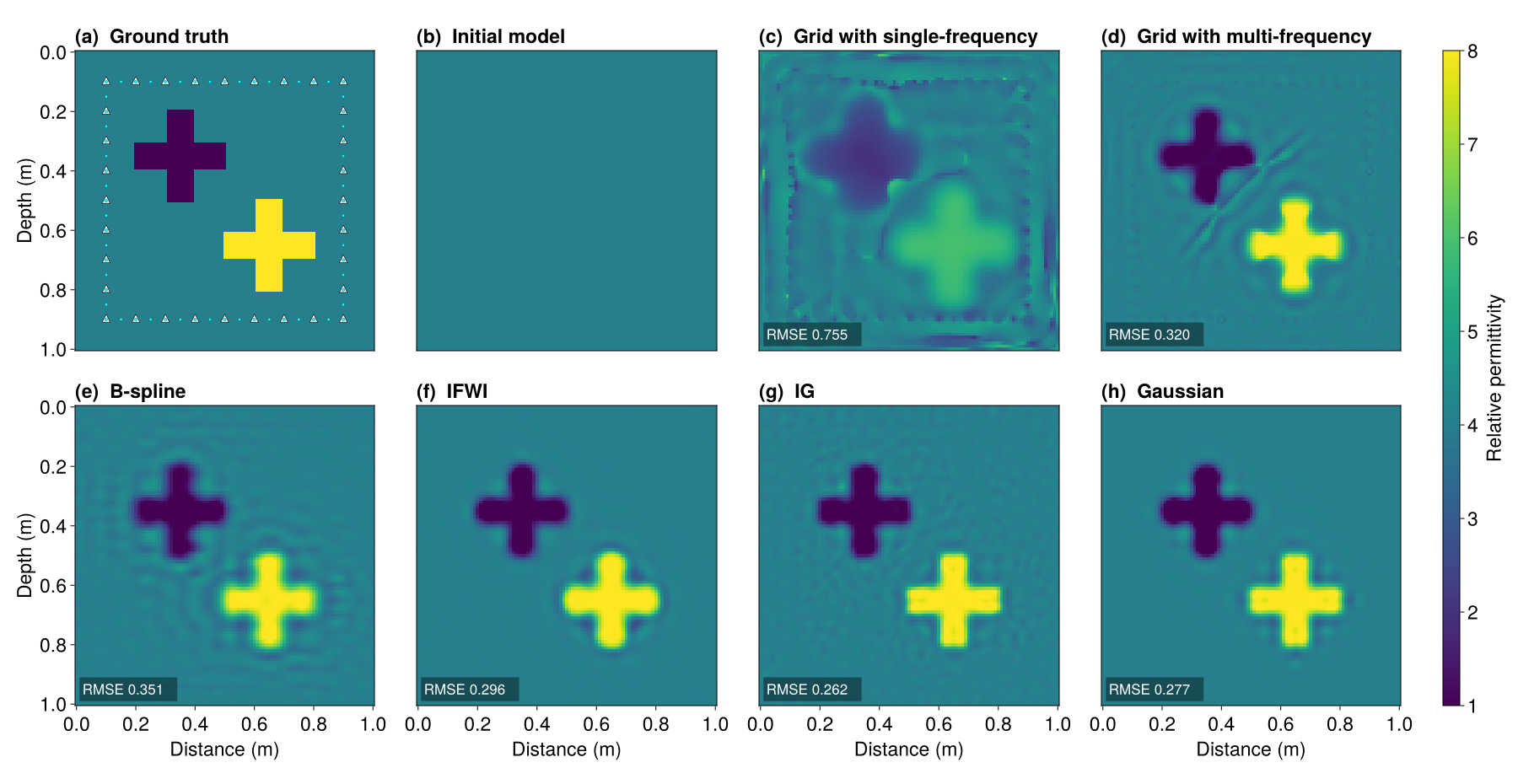}
    \caption{Double-cross benchmark with enclosing acquisition. (a) True relative permittivity, with sources marked by white triangles and receivers by cyan dots. (b) Initial relative permittivity. (c)-(h) Reconstructions after 2000 parameter updates. IG denotes IG-FWI, and Gaussian denotes Gaussian-Reparameterized FWI.}
    \label{fig-cross-models}
\end{figure}

We adapt the cross-shaped model for single-parameter inversion. Two crosses with relative permittivities of 1 and 8 are embedded in a background of 4 on a $101 \times 101$ grid with 0.01 m spacing (Fig.~\ref{fig-cross-models}(a)). Conductivity is fixed at $8 \times 10^{-4}$ S/m throughout the model. The acquisition consists of 32 source positions and 64 receiver positions along the perimeter of a square enclosing both crosses. The reference data are generated with a Ricker wavelet with a dominant frequency of 400 MHz and sampled at 0.02 ns for 1500 time steps. All six runs start from a uniform relative permittivity of 4 (Fig.~\ref{fig-cross-models}(b)) and use 2000 Adam updates.

We specify the benchmark baselines here for reference in the subsequent experiments. The single-frequency grid baseline fits the unfiltered data from the 400 MHz source with an Adam learning rate of $10^{-3}$. The multifrequency grid baseline uses four stages of 500 updates with a learning rate of $10^{-2}$ and carries the optimizer state across stages. The first three stages use separately generated Ricker wavelets with dominant frequencies of 100, 200, and 400 MHz. At each of these stages, both the observed and predicted waveforms are simulated with the same source wavelet and low-pass filtered at its dominant frequency. The final stage fits the unfiltered waveforms from the 400 MHz source. The cubic B-spline baseline fits the 400 MHz data throughout and halves the vertical knot spacing from 16 to 8, 4, and 2 grid cells at updates 400, 800, and 1200. The horizontal knot spacing is twice the vertical spacing. Each refinement preserves the current permittivity field and resets the Adam state. The B-spline learning rate is $10^{-2}$ for the double-cross benchmark and $5 \times 10^{-2}$ for both surface Overthrust benchmarks.

\begin{figure}[htbp]
    \centering
    \includegraphics[width=0.72\linewidth]{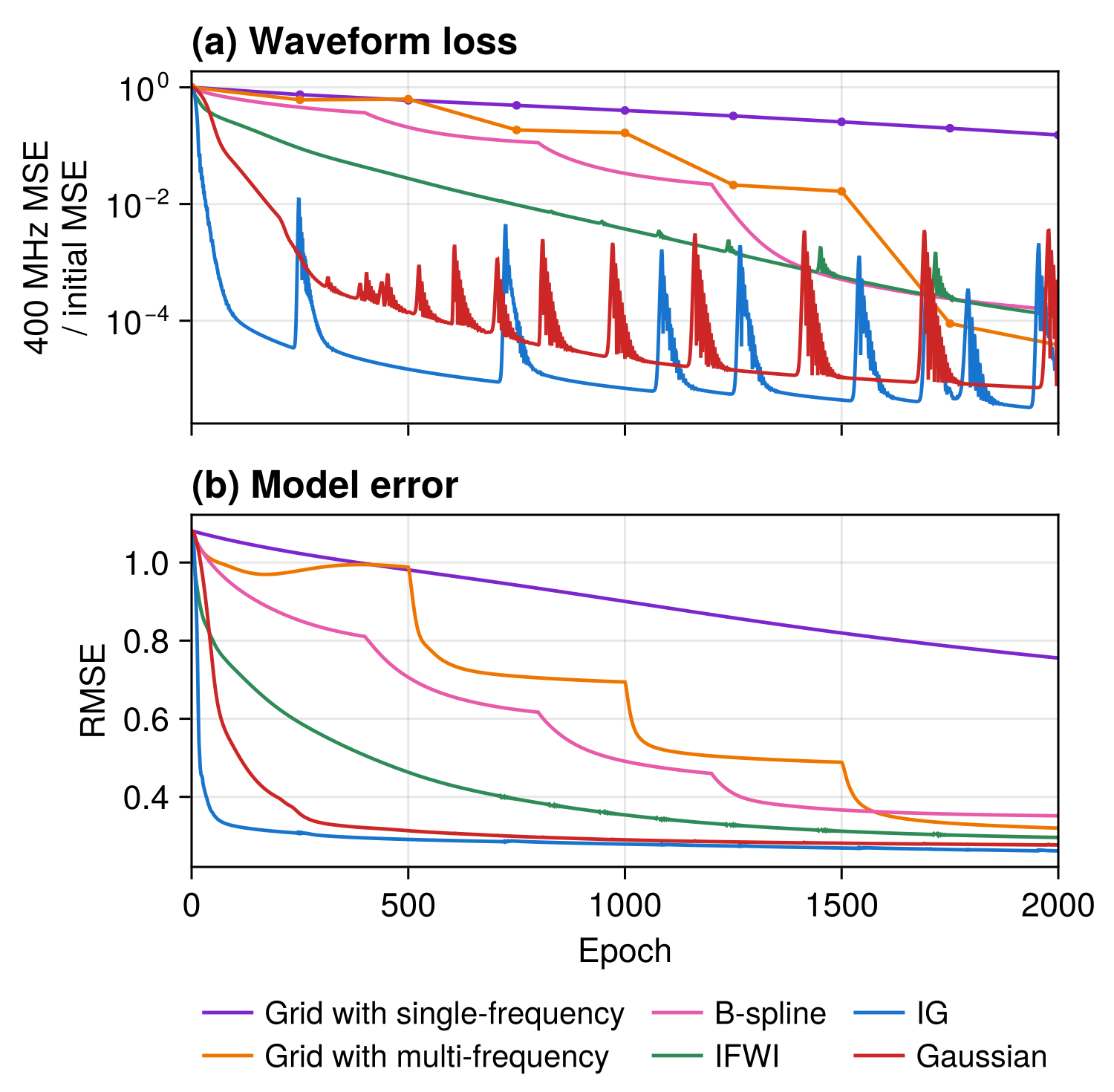}
    \caption{Convergence for the double-cross benchmark. (a) Mean squared waveform error on the unfiltered 400 MHz data divided by its initial value. The multiscale inversion shown in orange markers represents evaluations on the same unfiltered 400 MHz data every 250 updates. (b) Relative-permittivity RMSE over the full model grid. }
    \label{fig-cross-convergence}
\end{figure}

The IFWI baseline uses a sinusoidal coordinate network with four hidden layers of 256 units each, a sinusoidal frequency factor of 15, and a learning rate of $2 \times 10^{-5}$. IG-FWI combines a sinusoidal coordinate network with 16 multiresolution grids and uses a small multilayer perceptron to decode the combined features \cite{ChenEtAl2026}. Each grid stores two features per node, and IG-FWI uses an Adam learning rate of $10^{-3}$. Both neural baselines fit the unfiltered 400 MHz waveforms.

The single-frequency grid inversion run recovers the approximate locations of both anomalies, but the arms are blurred, and artifacts appear near the acquisition perimeter (Fig.~\ref{fig-cross-models}(c)). The multifrequency inversion run recovers both cross shapes more clearly, with an RMSE of 0.320, but a diagonal artifact crosses the background between the two targets (Fig.~\ref{fig-cross-models}(d)). The B-spline reconstruction delineates both crosses but leaves ripples in the background, particularly around the high-permittivity cross (Fig.~\ref{fig-cross-models}(e)). IFWI produces a smoother background, but localized low-permittivity anomalies appear near the right-angle corners of the high-permittivity cross, where its boundary is less distinct (Fig.~\ref{fig-cross-models}(f)). IG-FWI sharpens the cross outlines and achieves the lowest full-grid RMSE of 0.262, although weak fluctuations remain in the background (Fig.~\ref{fig-cross-models}(g)). Gaussian-Reparameterized FWI preserves the arms of both crosses with a more uniform background and attains an RMSE of 0.277 (Fig.~\ref{fig-cross-models}(h)). Thus, under enclosing acquisition, its accuracy is comparable to that of IG-FWI.

The convergence curves show different rates of waveform fitting and model recovery (Fig.~\ref{fig-cross-convergence}). IG-FWI reduces model RMSE most rapidly at the start, followed by Gaussian-Reparameterized FWI, whereas IFWI improves more gradually. The multifrequency grid and B-spline curves show distinct drops in model error after changes in the frequency band and knot spacing, respectively. IG-FWI and Gaussian-Reparameterized FWI show intermittent waveform-loss spikes with much smaller changes in model RMSE. With illumination from all four sides, five of the six methods recover both crosses from the uniform starting model and reach final RMSEs between 0.262 and 0.351. This is consistent with most methods avoiding poor local minima under the idealized enclosing acquisition.

\subsection{Overthrust with Surface Multioffset Acquisition}

This experiment tests whether Gaussian-Reparameterized FWI can recover fine layering and lateral changes in permittivity when all sources and receivers are confined to the surface. The permittivity model is adapted from the SEG/EAGE Overthrust model \cite{AminzadehEtAl1997}. It contains thin layers that bend through the center of the domain and a higher-permittivity unit near the base. A range of offsets is recorded for each shot, but the model is illuminated from above rather than from all four sides as in the double-cross benchmark.

The model is sampled on a grid of 200 horizontal cells and 100 vertical cells with 0.01 m spacing. The upper three rows represent air. The uniform subsurface starting model has a relative permittivity of 7, and conductivity is fixed at $8 \times 10^{-4}$ S/m below the surface and zero in air. Eight sources distributed along the surface emit a 400 MHz Ricker wavelet, and each shot is recorded at the same 199 receiver positions. The records contain 1500 samples at 0.02 ns intervals. The conventional single-frequency grid inversion failed to resolve both crosses clearly even under the idealized enclosing acquisition (Fig.~\ref{fig-cross-models}(c)), so we omit it from the remaining benchmarks. We compare the multiscale grid, B-spline, IFWI, IG-FWI, and Gaussian parameterizations after 2000 parameter updates, using the baseline settings described for the numerical experiments.

\begin{figure}[htbp]
    \centering
    \includegraphics[width=\linewidth]{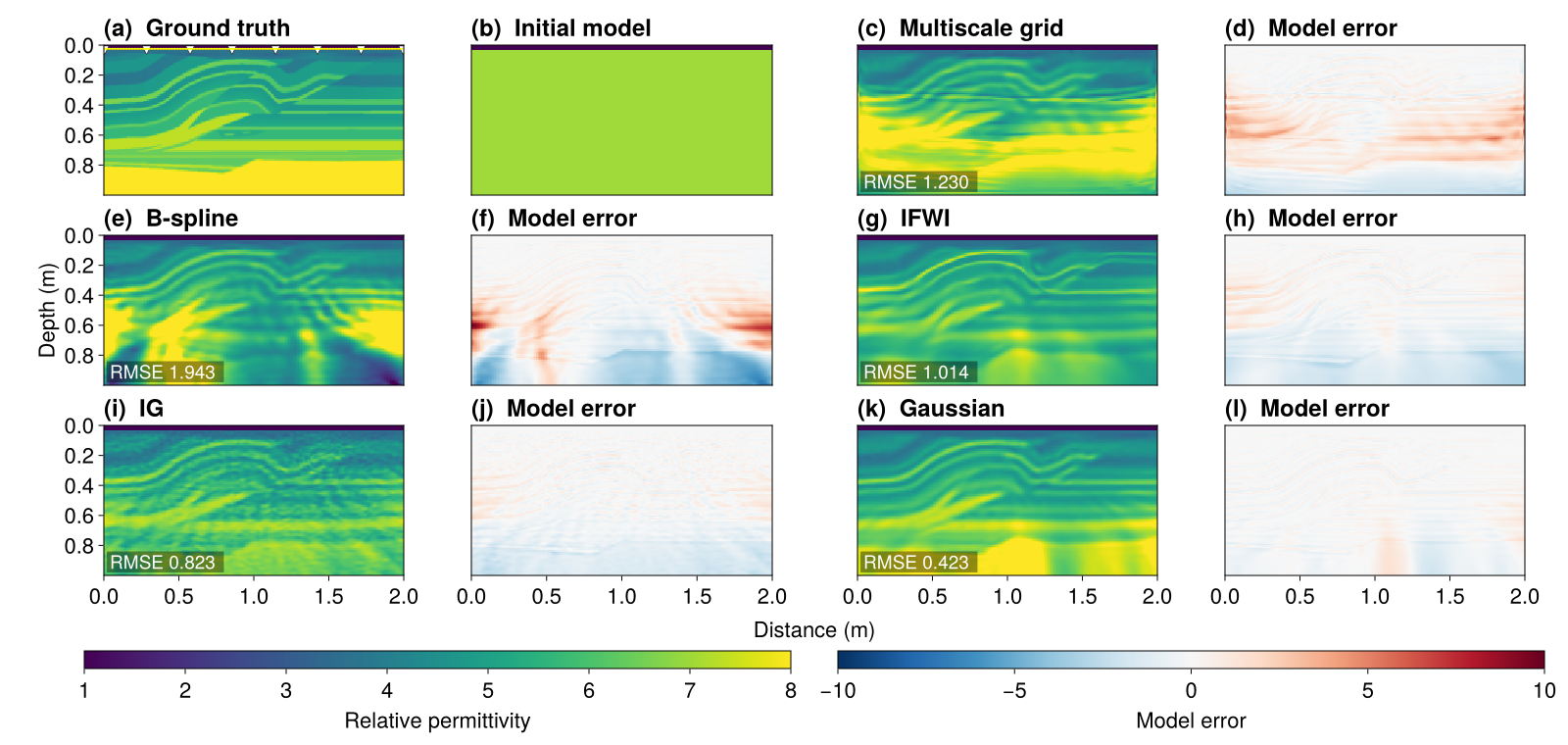}
    \caption{Overthrust reconstructions with surface multioffset acquisition. (a) True relative permittivity, with sources marked by white triangles and receivers by yellow dots. (b) Initial relative permittivity. (c), (e), (g), (i), and (k) Reconstructions after 2000 parameter updates. (d), (f), (h), (j), and (l) Corresponding model errors, computed as reconstructed minus true relative permittivity. RMSE is calculated over the subsurface cells. IG denotes IG-FWI, and Gaussian denotes Gaussian-Reparameterized FWI.}
    \label{fig-overthrust-models}
\end{figure}

\begin{figure}[htbp]
    \centering
    \includegraphics[width=0.72\linewidth]{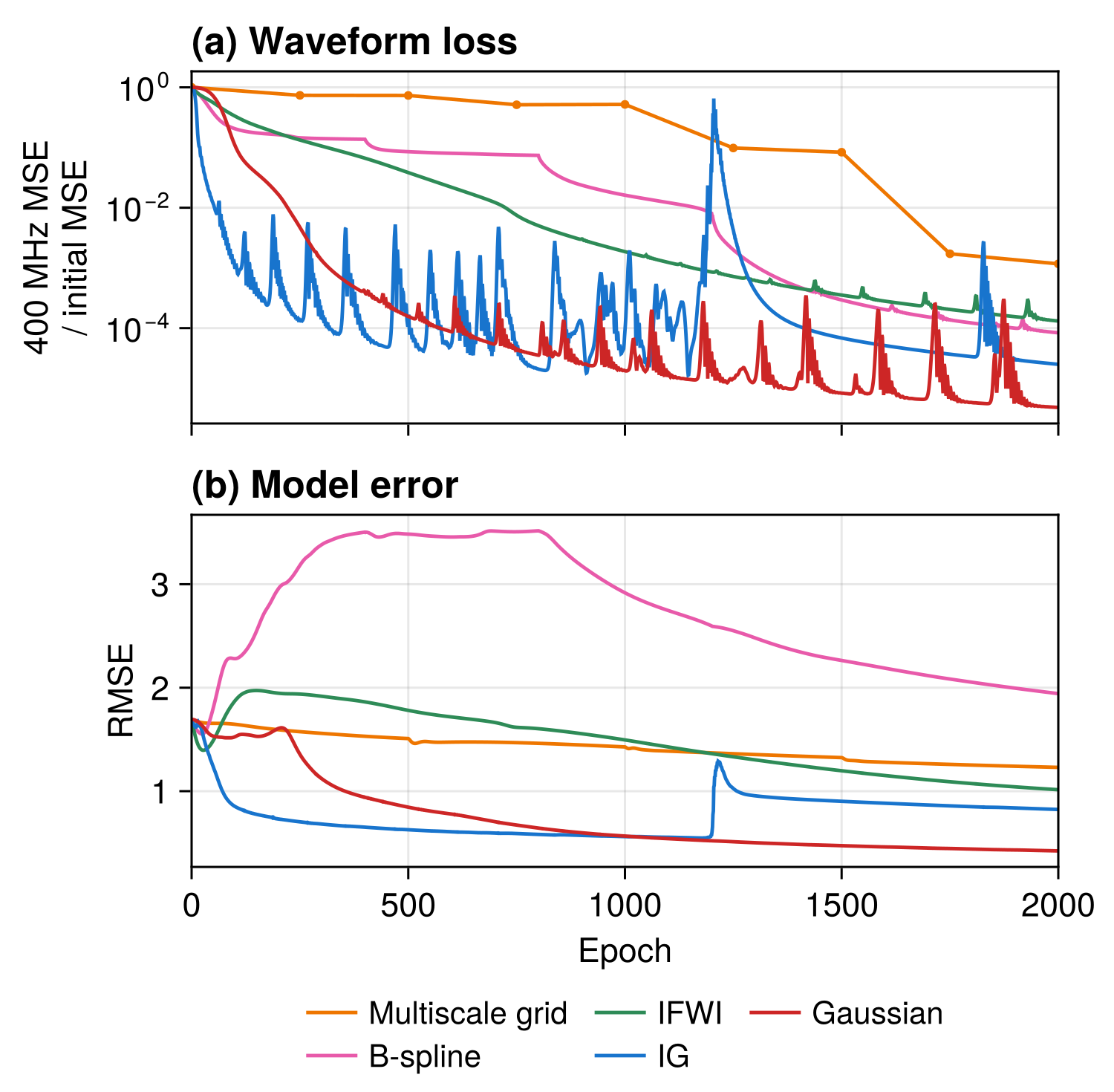}
    \caption{Convergence for the surface multioffset Overthrust benchmark. (a) Mean squared waveform error on the unfiltered data from the 400 MHz source, normalized by the corresponding error for the starting model. The multiscale inversion shown in orange markers represents evaluations on the same unfiltered 400 MHz data every 250 updates. (b) Relative-permittivity RMSE over the subsurface cells.}
    \label{fig-overthrust-convergence}
\end{figure}

The multiscale grid and B-spline reconstructions recover the shallow bend, but both overestimate permittivity across parts of the middle section and underestimate it near the base (Fig.~\ref{fig-overthrust-models}(c)--(f)). These errors are more pronounced in the B-spline result, particularly toward the sides of the model. IFWI recovers the main shallow bend, but some shallow interfaces are distorted, the deeper layers are diffuse, and the basal contrast is weak (Fig.~\ref{fig-overthrust-models}(g) and (h)). IG-FWI lowers the subsurface RMSE from 1.014 for IFWI to 0.823, although short-wavelength fluctuations interrupt the lateral continuity of several layers (Fig.~\ref{fig-overthrust-models}(i) and (j)). Gaussian-Reparameterized FWI better preserves the continuity of the curved layers and recovers more of the high-permittivity basal unit, with some lateral variation remaining at depth (Fig.~\ref{fig-overthrust-models}(k) and (l)). It achieves the lowest subsurface RMSE of 0.423 among the tested methods in this benchmark.

IG-FWI reduces the model error most rapidly in the first few hundred updates, but its RMSE rises sharply near update 1200 and then declines to 0.823 (Fig.~\ref{fig-overthrust-convergence}(b)). Gaussian-Reparameterized FWI improves more gradually at first and overtakes IG-FWI in model RMSE after approximately 1000 updates. The B-spline run fits the waveforms more closely than the multiscale grid run by the end, but its model RMSE remains above that of the starting model. Gaussian-Reparameterized FWI achieves the lowest waveform loss and model RMSE at the end of the benchmark (Fig.~\ref{fig-overthrust-convergence}(a) and (b)).

\subsection{Overthrust with Surface Common-Offset Acquisition}

Common-offset recording is the most widely used acquisition mode in commercial GPR surveys \cite{AngelisEtAl2021, HuEtAl2025}. Moving a transmitter and receiver together at a fixed separation allows rapid acquisition of densely sampled profiles. A dense profile, however, still samples only one offset at each position and lacks the wide-angle information available in surveys with a broader range of source-receiver separations. Compared with the enclosing and surface multioffset geometries, this reduced angular coverage can make FWI more susceptible to cycle skipping and convergence to poor local minima.

We retain the Overthrust permittivity model, the uniform subsurface starting value of 7, and the 400 MHz acquisition wavelet from the multioffset experiment. The common-offset survey consists of 50 source-receiver pairs distributed along the surface. Each source is paired with one receiver 0.04 m to its right, yielding one trace per shot. We compare the same five methods after 2000 parameter updates.

\begin{figure}[htbp]
    \centering
    \includegraphics[width=\linewidth]{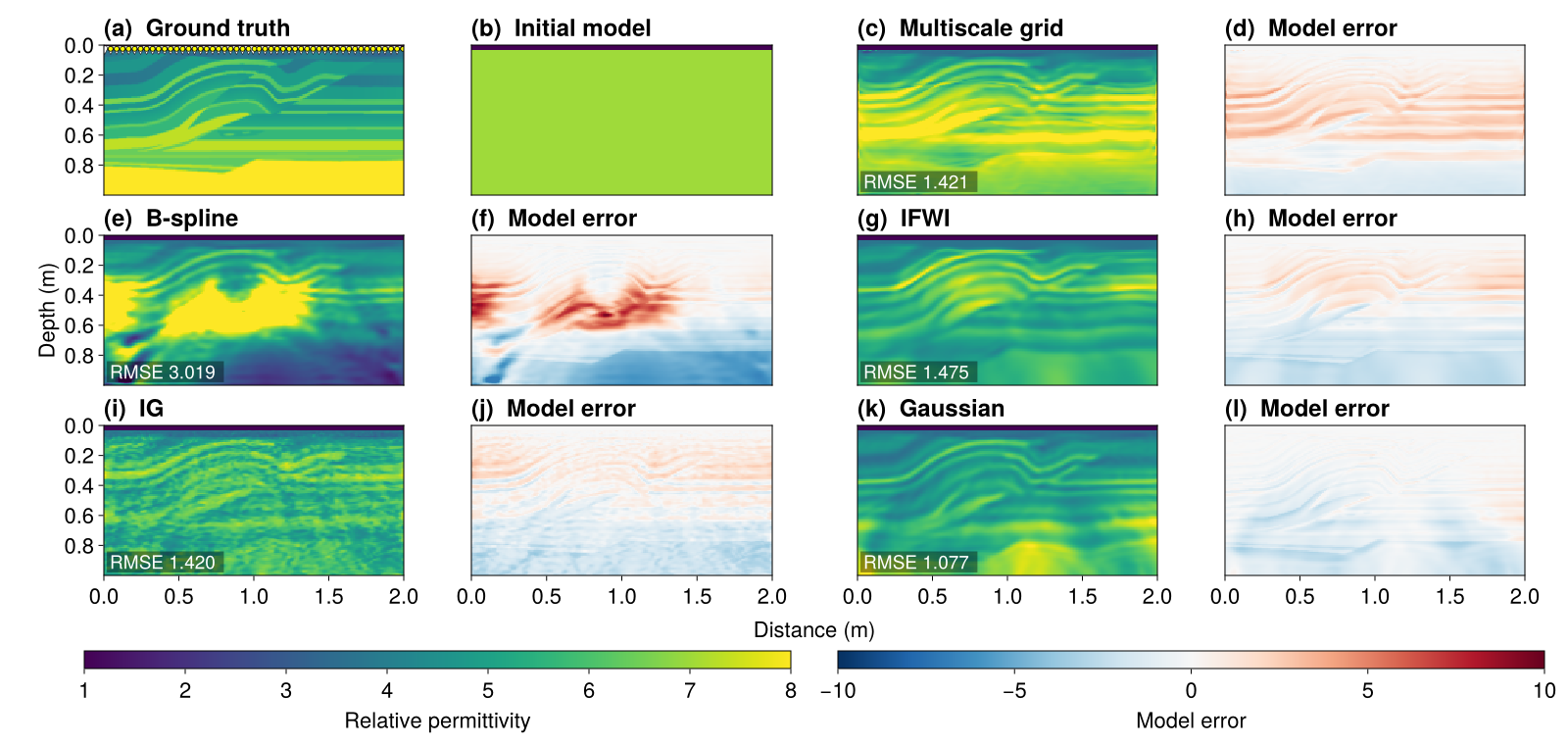}
    \caption{Overthrust reconstructions with surface common-offset acquisition. (a) True relative permittivity, with sources marked by white triangles and receivers by yellow dots. (b) Initial relative permittivity. (c), (e), (g), (i), and (k) Reconstructions after 2000 parameter updates. (d), (f), (h), (j), and (l) Corresponding model errors, computed as reconstructed minus true relative permittivity. RMSE is calculated over the subsurface cells. IG denotes IG-FWI, and Gaussian denotes Gaussian-Reparameterized FWI.}
    \label{fig-common-offset-models}
\end{figure}

\begin{figure}[htbp]
    \centering
    \includegraphics[width=0.72\linewidth]{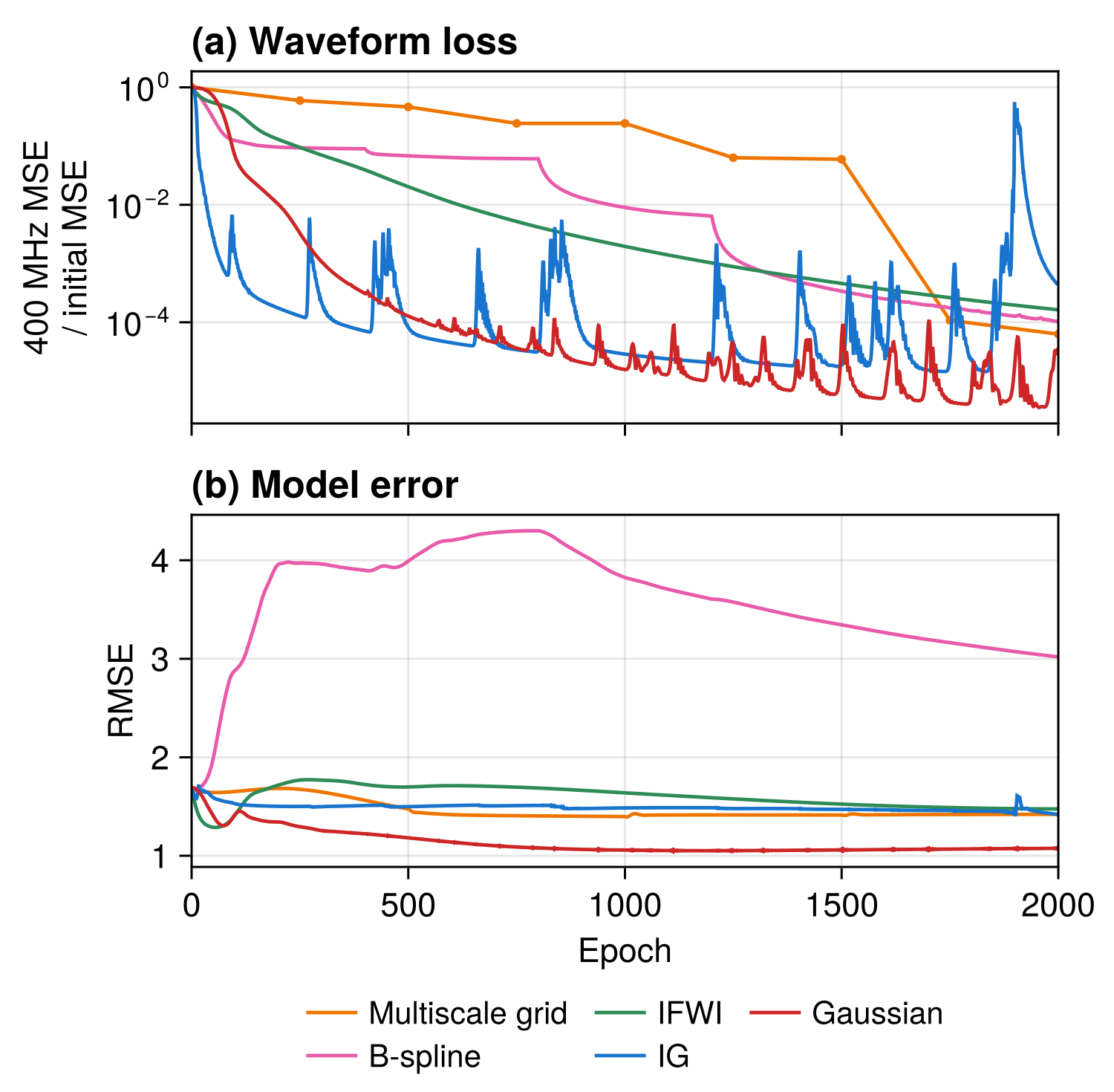}
    \caption{Convergence for the surface common-offset Overthrust benchmark. (a) Mean squared waveform error on the unfiltered data from the 400 MHz source, normalized by the corresponding error for the starting model. The multiscale inversion shown in orange markers represents evaluations on the same unfiltered 400 MHz data every 250 updates. (b) Relative-permittivity RMSE over the subsurface cells.}
    \label{fig-common-offset-convergence}
\end{figure}

All five methods yield higher subsurface RMSEs with common-offset data than with multioffset data (Figs.~\ref{fig-common-offset-models} and \ref{fig-overthrust-models}). The effect of losing wide-angle coverage is clearest in the deep high-permittivity layer. Its permittivity is generally underestimated, and its upper contact is poorly defined, making the layer thickness difficult to recover along the profile. The multiscale grid reconstruction follows the shallow bend but overestimates permittivity across several layers in the middle of the model and underestimates the basal unit (Fig.~\ref{fig-common-offset-models}(c) and (d)). B-spline gives larger errors, with a broad high-permittivity artifact in the middle and a pronounced low bias at depth (Fig.~\ref{fig-common-offset-models}(e) and (f)).

IFWI recovers the shallow layering more clearly than the deeper permittivity structure (Fig.~\ref{fig-common-offset-models}(g) and (h)). A similar loss of accuracy at depth is evident in the multioffset Overthrust results of Sun et al.\ \cite{SunEtAl2025GPR}. In the common-offset IG-FWI result, short-wavelength artifacts are more pronounced and obscure several interfaces that can be traced laterally in the multioffset reconstruction (Figs.~\ref{fig-common-offset-models}(i) and \ref{fig-overthrust-models}(i)). Gaussian-Reparameterized FWI preserves the curved layering and achieves the lowest common-offset RMSE of 1.077, compared with 0.423 for its multioffset run. Even in this reconstruction, the deep layer is recovered only in segments, and neither its permittivity nor its thickness is reproduced consistently along the profile (Fig.~\ref{fig-common-offset-models}(k) and (l)).

The model RMSEs of the multiscale grid, IFWI, and IG-FWI runs converge to similar values between 1.420 and 1.475, despite distinct convergence trajectories (Fig.~\ref{fig-common-offset-convergence}(b)). IFWI reaches a lower model error early, then loses part of that improvement as waveform fitting proceeds. The B-spline model error rises above 4 before declining to 3.019. Gaussian-Reparameterized FWI reaches an RMSE of about 1.05 midway through the run, and the error changes little thereafter. It achieves the lowest final normalized waveform loss and model RMSE (Fig.~\ref{fig-common-offset-convergence}(a) and (b)).

\subsection{Field Example}

\begin{figure}[htbp]
    \centering
    \includegraphics[width=\linewidth]{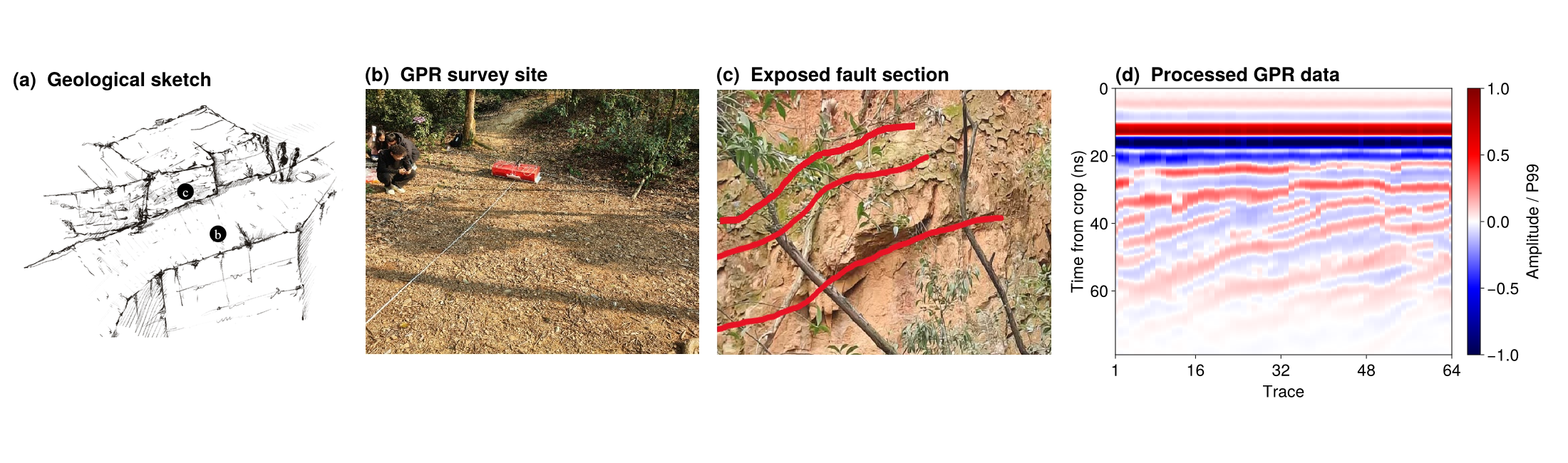}
    \caption{Geological setting and GPR data from the Yuelu Mountain fault site. (a) Geological sketch. (b) GPR survey line on the hanging-wall footpath. (c) Fault exposure with three bedding contacts marked by red lines. (d) Processed common-offset record used for inversion. Time is measured from the start of the retained window, and amplitudes are normalized by the 99th percentile of their absolute values.}
    \label{fig-yuelu-overview}
\end{figure}

We apply Gaussian-Reparameterized FWI to image the shallow dielectric structure beneath a weathered soil cover near a fault on the southeastern flank of Yuelu Mountain, Hunan Province, China. The survey follows a compacted footpath on the hanging wall, where the soil conceals the underlying bedding. The nearby fault exposure reveals three bedding contacts in interbedded siltstone and marlstone of the Upper Devonian Huangjiadong Formation (Fig.~\ref{fig-yuelu-overview}(a)--(c)), but the continuation of these contacts beneath the survey line cannot be traced directly. The exposed bedding provides geological context for interpreting the permittivity contrasts recovered from the common-offset GPR data.

The original survey comprised seven common-offset lines acquired with a nominal 100 MHz GSSI antenna. We use line 005 and retain every second trace from its 128 original traces, giving 64 traces at 0.10 m spacing. We band-pass filter the records between 20 and 300 MHz, resample them in time, and retain a window of approximately 79 ns (Fig.~\ref{fig-yuelu-overview}(d)). In the forward model, the source-receiver separation is 0.50 m, and the grid spacing is 0.025 m in both directions. We invert for relative permittivity with subsurface conductivity fixed at $5 \times 10^{-4}$ S/m. Our point-source approximation does not explicitly model the antenna response or antenna--ground coupling, both of which can affect GPR waveforms \cite{stadler2022developing, giannakis2018realistic}.

\begin{figure}[htbp]
    \centering
    \includegraphics[width=0.82\linewidth]{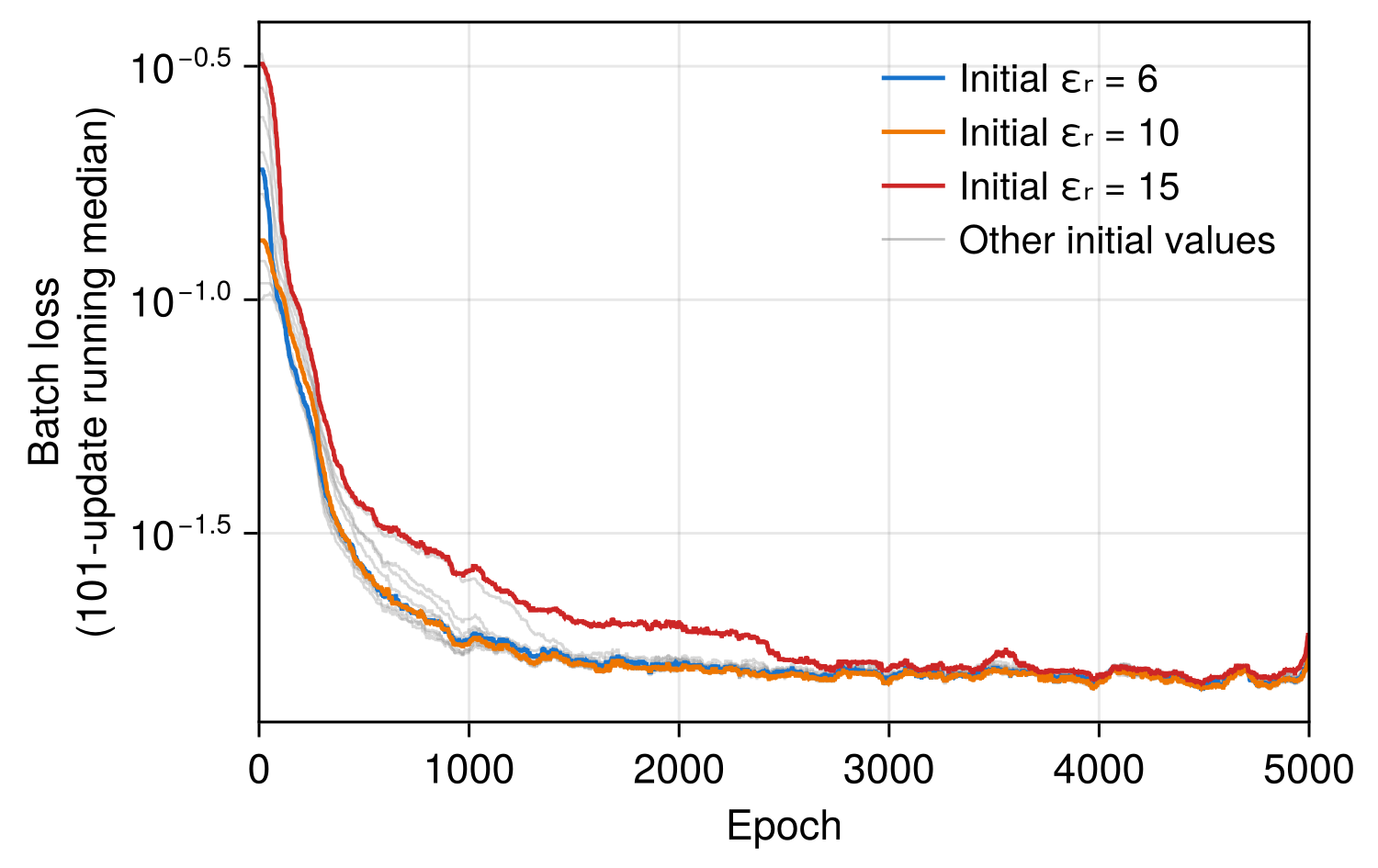}
    \caption{Convergence from 11 uniform starting models at Yuelu. The curves show the 101-update running median of the mean squared residual on low-pass filtered batches, normalized by the mean squared amplitude of the measured record. Colored curves highlight initial relative permittivities of 6, 10, and 15. One epoch corresponds to one parameter update.}
    \label{fig-yuelu-convergence}
\end{figure}

\begin{figure}[htbp]
    \centering
    \includegraphics[width=\linewidth]{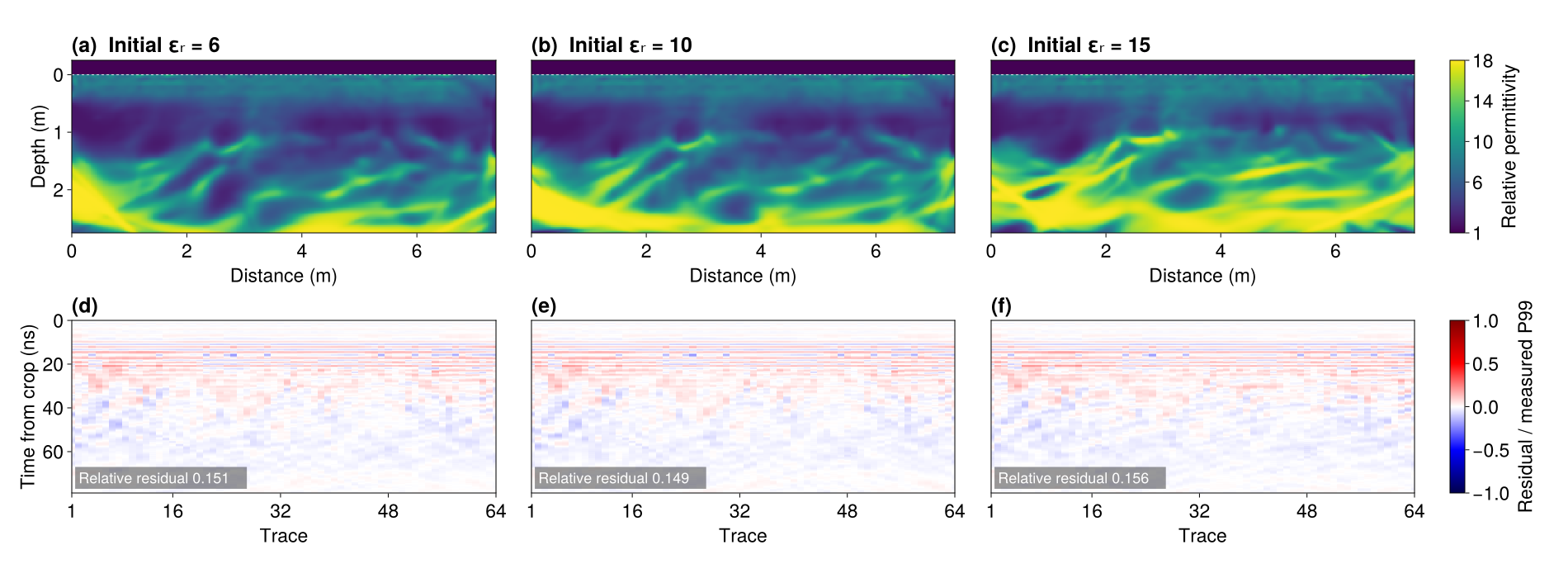}
    \caption{Yuelu reconstructions and waveform residuals after 5000 parameter updates. (a)-(c) Relative-permittivity models from uniform starting values of 6, 10, and 15. White dashed lines mark the ground surface. (d)-(f) Predicted minus measured waveforms for the corresponding models, displayed relative to the 99th percentile of the absolute measured amplitude. The annotated relative residual is the ratio of the residual norm to the measured data norm over all 64 traces.}
    \label{fig-yuelu-models}
\end{figure}

The background permittivity beneath the survey line is not known a priori, and the covered bedding cannot be used to build a layered starting model. We therefore test 11 uniform subsurface starting models with relative permittivities from 5 to 15 in increments of one. All runs use the same estimated source wavelet, the same subsurface permittivity bounds of 2 and 18, and the same sequence of randomly selected eight-trace mini-batches for 5000 parameter updates. During optimization, the batch misfit is evaluated on low-pass filtered predicted and measured waveforms normalized by the root-mean-square amplitude of the full measured record. Although the run initialized at 15 takes longer to descend initially, all 11 trajectories reach comparable batch losses after approximately 3000 updates (Fig.~\ref{fig-yuelu-convergence}). Evaluated over the full 64-trace record without the training low-pass filter, the relative waveform residual norm decreases from 0.366--0.670 before inversion to 0.149--0.156 after 5000 updates. As illustrated for representative starting permittivities of 6, 10, and 15 in Fig.~\ref{fig-yuelu-models}(d)--(f), the final residuals are small relative to the measured waveforms and exhibit consistent spatial patterns across starting models, with relative norms of 0.151, 0.149, and 0.156, respectively.

This consistency extends from waveform fitting to the recovered subsurface structure. In the corresponding permittivity reconstructions (Fig.~\ref{fig-yuelu-models}(a)--(c)), all three runs recover a shallow low-permittivity zone underlain by three prominent dipping bands of permittivity contrast. The geometry of these bands aligns qualitatively with the three bedding contacts exposed at the adjacent fault outcrop (Fig.~\ref{fig-yuelu-overview}(c)), supporting the interpretation that the exposed interbedded strata continue beneath the weathered footpath cover.

\begin{figure}[htbp]
    \centering
    \includegraphics[width=\linewidth]{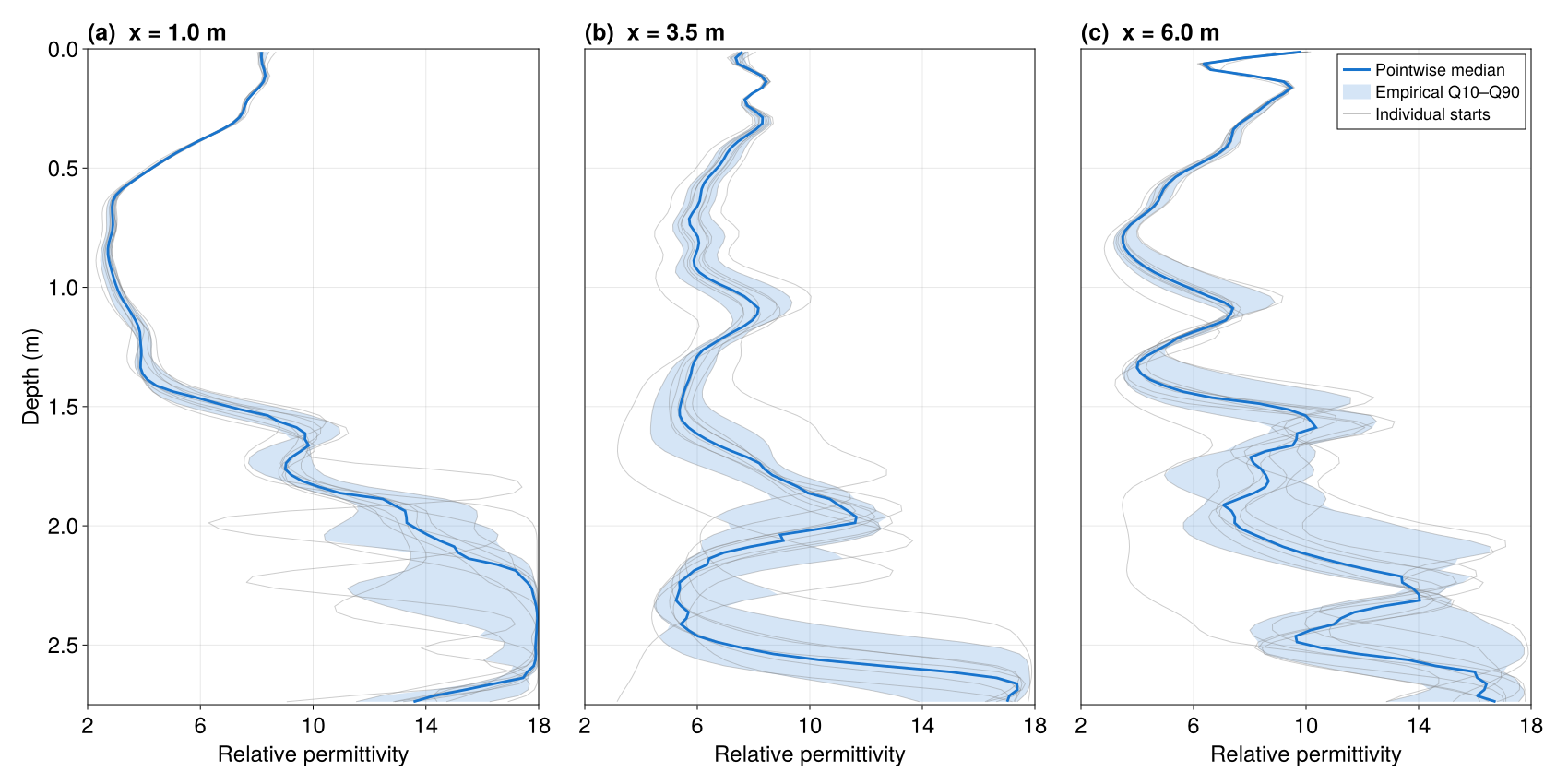}
    \caption{Relative-permittivity profiles for all 11 starting models at Yuelu. (a) $x=1.0$ m. (b) $x=3.5$ m. (c) $x=6.0$ m. Gray curves show individual reconstructions, and the blue curve shows their median at each depth. Shading spans the empirical 10th to 90th percentiles across the tested starting models. Depth is measured from the ground surface.}
    \label{fig-yuelu-profiles}
\end{figure}

The vertical profiles across all 11 inversions confirm that the primary shallow contrasts recur at consistent depths despite the threefold range of starting values (Fig.~\ref{fig-yuelu-profiles}(a)--(c)). At $x=1.0$ m, the profiles share a shallow low-permittivity interval followed by a marked increase near 1.5 m depth; at $x=3.5$ and $6.0$ m, they consistently capture a local maximum near 1.1 m and an underlying decrease. Below approximately 2 m, the deeper high-permittivity zones vary more noticeably in amplitude and thickness. Averaged across the profile width, the pointwise span between the empirical 90th and 10th percentiles increases from 0.44 in the upper 0.5 m to 5.15 between 2.0 and 2.75 m depth, reflecting the weaker constraint imposed by deep reflections attenuated by geometric spreading and propagation losses. The repeatable recovery of the upper interfaces demonstrates that Gaussian-Reparameterized FWI can image concealed shallow contacts from a simple uniform initial guess without prior knowledge of the background permittivity or layer boundaries.

\section{Discussion}

\subsection{How Gaussian Geometry Shapes Model Updates}
\label{sec-discussion-geometry}

To examine how the geometric degrees of freedom analyzed in Section~\ref{sec-methods-jacobian} affect multi-iteration recovery, we conduct a fixed-capacity ablation on the surface multioffset Overthrust benchmark alongside the checkpoint diagnostic in Equation \eqref{eq-reference-update}. All four runs start from a uniform subsurface relative permittivity of 7 and use 2000 updates without densification. Three runs share the same 682 initial Gaussians and learn, respectively, only the amplitudes, the amplitudes and centers, or all six scalars per Gaussian, including the two principal scales parameterized by their logarithms and the rotation angle. This comparison tests the effect of adding geometric freedom at a fixed number of Gaussians. Another run learns only amplitudes on a denser fixed basis of 4092 Gaussians. It matches the full-geometry run's budget of 4092 trainable scalars and tests whether adding more fixed basis functions can provide the same benefit.

\begin{figure}[htbp]
    \centering
    \includegraphics[width=\linewidth]{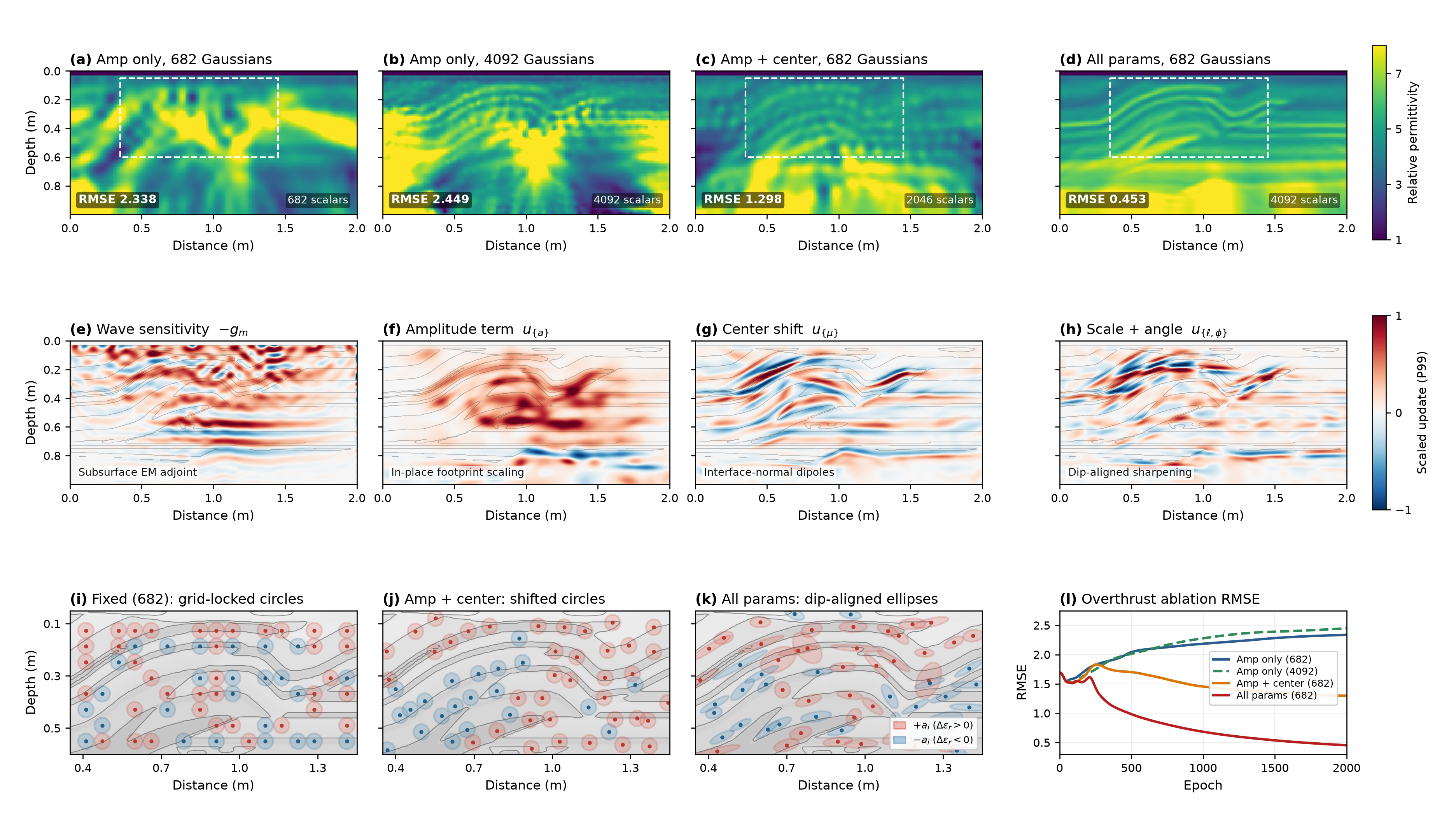}
    \caption{Fixed-capacity Overthrust ablation, first-order update decomposition, and learned Gaussian footprints. Top row, (a)--(d): reconstructions after 2000 updates without densification, using 682 amplitude-only Gaussians, 4092 amplitude-only Gaussians, 682 Gaussians with learnable amplitudes and centers, and 682 Gaussians with all parameters learnable, respectively. Dashed white boxes mark the central anticline window. Middle row, (e)--(h): negative subsurface electromagnetic adjoint gradient $-\mathbf{g}_m$ at update 1500 of the 682-Gaussian full-geometry run, followed by the first-order responses in Equation \eqref{eq-reference-update} for amplitudes, centers, and principal scales together with orientations. The responses are evaluated on the finest initial dyadic level ($\ell = 4$, 512 Gaussians). Bottom row, (i)--(k): representative Gaussian footprints ($0.8\sigma$ contours, colored by signed amplitude $a_i$) in the central anticline window ($x \in [0.35, 1.45]$ m, $z \in [0.05, 0.60]$ m), overlaid on the true permittivity and interface contours. Panel (l) shows the subsurface permittivity RMSE trajectories for all four runs.}
    \label{fig-geometry-mechanism}
\end{figure}

The top row of Fig.~\ref{fig-geometry-mechanism} shows the four reconstructions. With 682 Gaussians, the final subsurface permittivity RMSE is 2.338 with amplitudes alone (a), 1.298 when centers are also learned (c), and 0.453 when scales and orientations are learned as well (d). The dense fixed basis (b) reaches an RMSE of 2.449 and leaves oscillatory artifacts across the curved beds. The RMSE trajectories in panel (l) show how the four runs diverge during inversion. In this ablation, learning geometry therefore improves thin-layer recovery relative to increasing the number of fixed basis functions at the same parameter budget.

The middle row of Fig.~\ref{fig-geometry-mechanism} helps explain these differences. We use the adjoint gradient at update 1500 of the full-geometry run and evaluate the diagnostic on the finest initial dyadic level ($\ell = 4$, 512 Gaussians) to focus on local interface updates. The raw negative gradient (e) contains oscillatory fringes across reflectors, whereas the amplitude response (f) mainly changes contrast within beds. The center response (g) forms opposite-signed bands across the contacts in curved and flat beds, consistent with shifts normal to bedding. The joint scale and orientation response (h) concentrates near the thrust ramp, fold crest, and basal contact, where sharpening and reorientation can help separate adjacent layers. These maps are scaled separately and show the spatial pattern of each response rather than their relative magnitudes.

The final Gaussian footprints show how these local updates carry over to the recovered structure (Fig.~\ref{fig-geometry-mechanism}(i)--(k)). Moving centers brings circular footprints closer to reflectors, but many still span adjacent beds. When scales and orientations also vary, the footprints narrow across bedding and elongate along the curved layers. The median aspect ratio across all 682 Gaussians increases from 1.00 to 1.76, with a final 90th percentile of 4.00. Among Gaussians with an aspect ratio of at least 1.5 and $|a_i| > 0.08$, the median acute angle between the major axis and local true bedding is $9.4^\circ$, and $64.4\%$ lie within $15^\circ$. Together with the matched-budget result, this alignment indicates that movable, anisotropic footprints follow thin beds without spreading the same correction as far into neighboring layers.

\subsection{Sensitivity to the Starting Model}

Accurate starting models are difficult to obtain in field GPR surveys, especially where target interfaces are concealed beneath soil. One way to address this problem is to use a trained neural network to predict the starting model for GPR FWI \cite{huang2026deep}. In electromagnetic inverse scattering, {\"U}regen and Yapar used incident-field focusing within a Newton method to reduce dependence on an accurate initial guess \cite{uregen2024focusing}. Rather than estimating a better starting model, we test how the choice of model representation affects the reconstruction when each method is given the same starting model. While the Yuelu field survey demonstrated repeatable shallow interface recovery across a wide range of uniform starting permittivities (Fig.~\ref{fig-yuelu-profiles}), the true subsurface permittivity at the field site is unknown. The comparison therefore concerns the stability of the recovered interfaces rather than the uniqueness of the permittivity field. We therefore use the synthetic Overthrust benchmark to directly compare how IFWI, IG-FWI, and Gaussian-Reparameterized FWI respond to different starting models against a known ground truth.

\begin{figure}[htbp]
    \centering
    \includegraphics[width=\linewidth]{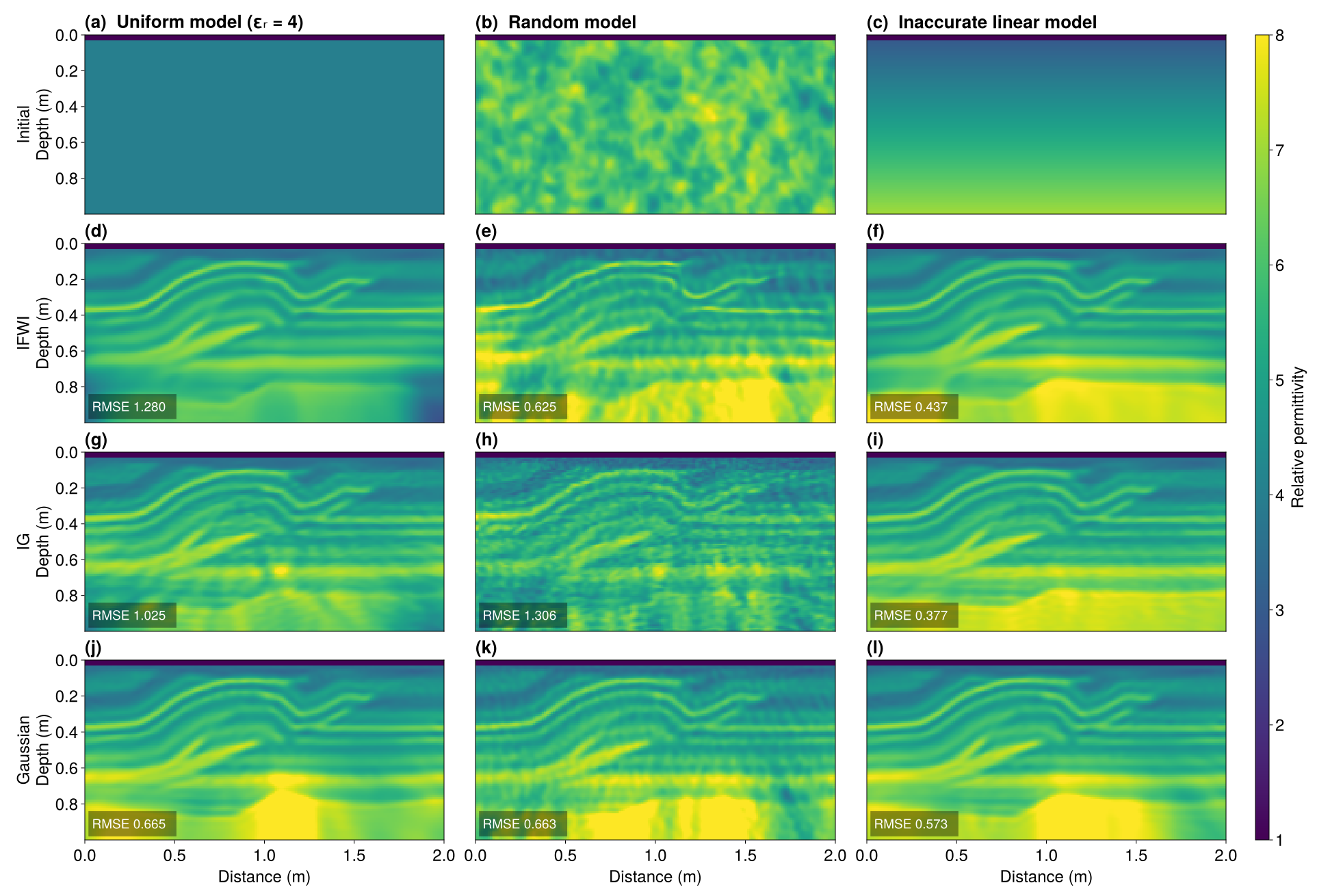}
    \caption{Sensitivity to the starting model in the surface multioffset Overthrust benchmark. (a)-(c) Uniform, spatially varying random, and depth-linear starting models. Reconstructions after 2000 parameter updates are shown for IFWI in (d)-(f), IG-FWI in (g)-(i), and Gaussian-Reparameterized FWI in (j)-(l). The RMSE is calculated over subsurface cells.}
    \label{fig-starting-model-sensitivity}
\end{figure}

We compare IFWI, IG-FWI, and Gaussian-Reparameterized FWI using the same eight-shot surface multioffset data. The three starting models differ in both their mean permittivity and their spatial structure (Fig.~\ref{fig-starting-model-sensitivity}(a)--(c)). The first is uniform with a subsurface relative permittivity of 4. The second is a spatially varying random field scaled to the interval from 4 to 8. The third is laterally uniform and increases linearly with depth from 3 to 7. The linear model captures the broad increase of permittivity with depth, but it contains none of the curved layers. We compare all reconstructions after 2000 parameter updates.

From the uniform starting model, Gaussian-Reparameterized FWI recovers both the curved layering and a clearer contrast near the base, giving an RMSE of 0.665 compared with 1.280 for IFWI and 1.025 for IG-FWI (Fig.~\ref{fig-starting-model-sensitivity}(d), (g), and (j)). From the random starting model, the Gaussian and IFWI reconstructions have similar RMSEs of 0.663 and 0.625, respectively. The curved layers remain visible in both, whereas short-wavelength artifacts in the IG-FWI result obscure parts of their lateral continuity (Fig.~\ref{fig-starting-model-sensitivity}(e), (h), and (k)). When the starting model includes the broad depth trend, IFWI and IG-FWI recover the deep high-permittivity unit more clearly and achieve lower RMSEs than the Gaussian representation (Fig.~\ref{fig-starting-model-sensitivity}(f), (i), and (l)).

Gaussian-Reparameterized FWI has the smallest spread in final RMSE across the three starting models. Its RMSE ranges from 0.573 to 0.665, compared with 0.437 to 1.280 for IFWI and 0.377 to 1.306 for IG-FWI. The linear start gives the lowest model error for all three methods, but the Gaussian representation incurs a smaller increase in error when the starting model lacks the broad depth trend. Together with the Yuelu results, this comparison suggests that learnable Gaussian basis functions are particularly useful when the background permittivity is poorly known and the aim is to recover the main interfaces from a simple starting model.

\subsection{Sensitivity to Additive Noise}

\begin{figure}[htbp]
    \centering
    \includegraphics[width=\linewidth]{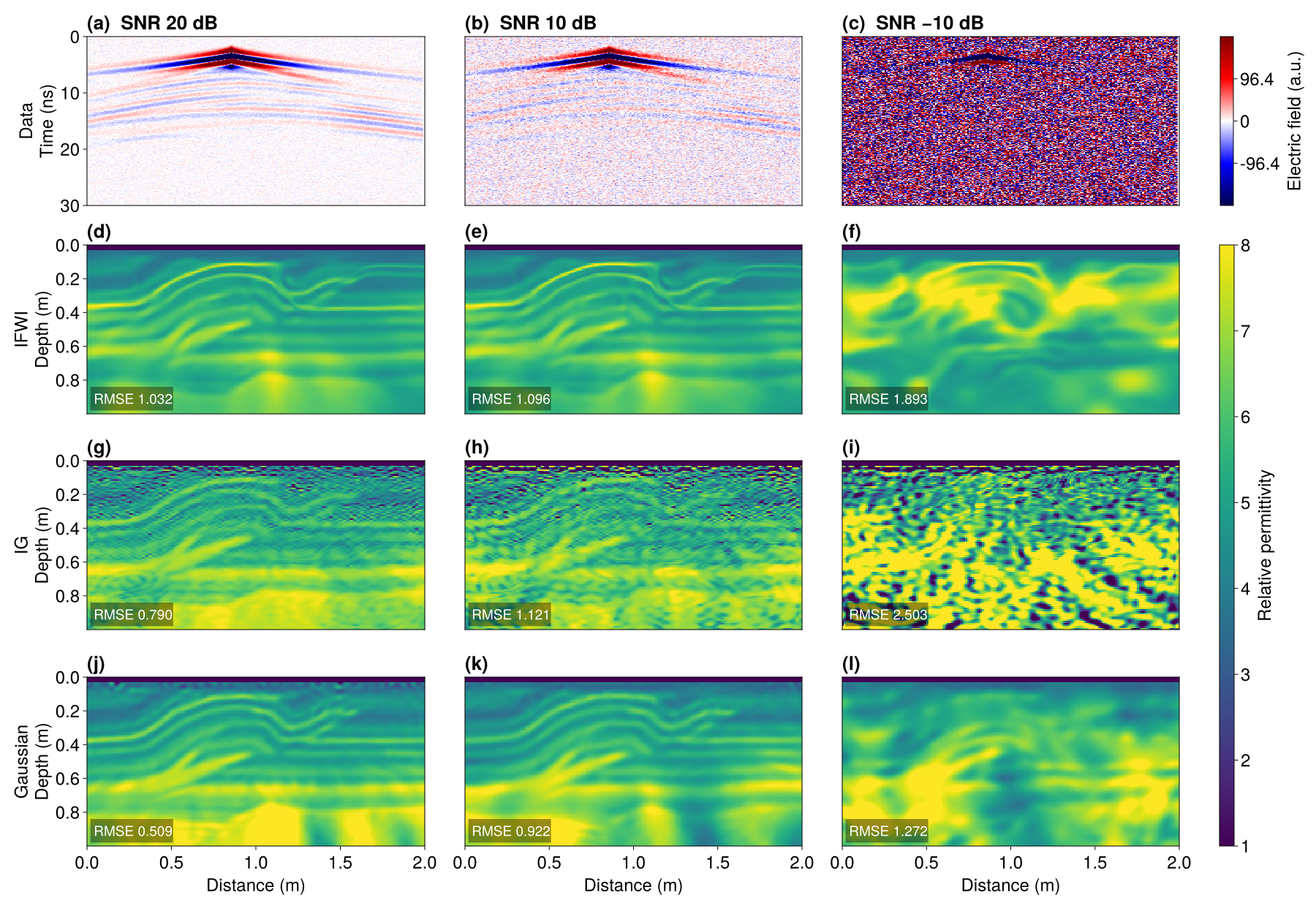}
    \caption{Effect of additive white Gaussian noise on the surface multioffset Overthrust inversion. (a)-(c) Fourth-shot records at SNRs of 20, 10, and $-10$ dB, shown on a common amplitude scale. Reconstructions are shown for IFWI in (d)-(f), IG-FWI in (g)-(i), and Gaussian-Reparameterized FWI in (j)-(l). RMSE is calculated over the subsurface cells.}
    \label{fig-noise-sensitivity}
\end{figure}

Field GPR records are often contaminated by noise, which can obscure weak reflections and make thin layers difficult to distinguish. Because FWI fits the recorded waveforms, reducing the data misfit can also introduce structure that is not present in the subsurface. In the surface multioffset Overthrust benchmark, we add white Gaussian noise at signal-to-noise ratios (SNRs) of 20, 10, and $-10$ dB. We scale the same noise realization to each level and compute the SNR from the mean signal and noise powers over all shots, receivers, and time samples. As the SNR decreases, the weaker reflections in the fourth shot become progressively harder to distinguish from the noise (Fig.~\ref{fig-noise-sensitivity}(a)--(c)).

At 20 dB, all three methods recover the main curved layers after 2000 updates, but IG-FWI introduces fine-scale fluctuations near the surface. Gaussian-Reparameterized FWI preserves the continuity of the curved layers and more of the deep high-permittivity unit, with a subsurface RMSE of 0.509 compared with 0.790 for IG-FWI and 1.032 for IFWI (Fig.~\ref{fig-noise-sensitivity}(d), (g), and (j)). At 10 dB, several interfaces remain traceable in the IFWI and Gaussian reconstructions, whereas stronger short-wavelength artifacts obscure parts of the layering in the IG-FWI result (Fig.~\ref{fig-noise-sensitivity}(e), (h), and (k)). At $-10$ dB, fine layering is poorly resolved by all three methods. The early Gaussian reconstruction still follows parts of the broad curved structure, but individual layers are no longer clearly separated (Fig.~\ref{fig-noise-sensitivity}(f), (i), and (l)).

At $-10$ dB, none of the three methods reliably recovers individual thin layers or their lateral continuity. Nevertheless, Gaussian-Reparameterized FWI has the lowest model RMSE among the reconstructions shown at each noise level. Its early reconstruction at $-10$ dB still preserves parts of the broad curved structure, showing that the Gaussian representation is more resistant to noise than IFWI and IG-FWI in these examples, even though fine layering remains unresolved.

\section{Conclusion}

We introduced Gaussian-Reparameterized FWI for 2-D time-domain GPR permittivity imaging. The method represents perturbations to a starting relative-permittivity model as a weighted sum of anisotropic Gaussian basis functions with signed amplitudes. At each iteration, the inversion updates the amplitudes, centers, principal-axis scales, and orientations of the existing Gaussians. A separate gradient-guided densification step periodically adds child Gaussians with half their parent's principal scales and zero initial amplitude, leaving the permittivity model unchanged at insertion. The analytic Jacobian and first-order responses at a fixed checkpoint show that changes in center, scale, and orientation produce dipole, width-adjusting, and quadrupole update patterns, respectively, whereas amplitude changes scale the existing footprint. In the Overthrust ablation, learning the basis geometry yielded a lower reconstruction error than using a denser fixed Gaussian basis with the same number of trainable parameters.

Across synthetic benchmarks spanning idealized four-sided illumination, surface multioffset recording, and surface common-offset recording, Gaussian-Reparameterized FWI was comparable to IG-FWI under enclosing acquisition and achieved the lowest subsurface permittivity RMSE among all compared grid, B-spline, neural, and hybrid baselines in both surface Overthrust benchmarks (0.423 for multioffset and 1.077 for common-offset). In robustness tests on surface multioffset Overthrust data, the Gaussian parameterization exhibited the smallest spread in final RMSE across uniform, random, and depth-linear starting models and preserved traceable curved structure down to 10 dB SNR, although severe noise ($-10$ dB) and single-offset aperture restrictions still limit thin-layer separation and deep high-permittivity recovery.

In the Yuelu Mountain common-offset field survey, inversions initialized from 11 uniform subsurface permittivities between 5 and 15 yielded relative waveform residuals of 0.149--0.156 and recovered a repeatable shallow low-permittivity zone underlain by three dipping dielectric contrasts that align qualitatively with bedding contacts exposed at the adjacent fault outcrop. At the same time, the spread among recovered profiles increased markedly below 2 m depth despite comparable waveform fits, highlighting the inherent loss of deep constraint caused by geometric spreading and attenuation in single-offset radar records. 

Future work will extend the anisotropic Gaussian parameterization to joint permittivity-conductivity inversion, include capacity-matched uniform refinement controls to separate placement scoring from basis growth, and generalize the explicit 2-D primitives to 3-D GPR acquisition.

\bibliographystyle{unsrtnat}
\bibliography{reference}

\end{document}